\documentclass[10pt,letterpaper]{article}

\usepackage[margin=1in]{geometry}
\usepackage[T1]{fontenc}
\usepackage[utf8]{inputenc}
\usepackage{lmodern}
\usepackage[scaled=0.90]{helvet}
\usepackage{microtype}

\usepackage{amsmath,amssymb,mathtools}
\usepackage{booktabs}
\usepackage{array}
\usepackage{multirow}
\usepackage{xcolor}
\usepackage{enumitem}
\usepackage{caption}
\usepackage{float}
\usepackage[numbers,sort&compress]{natbib}
\usepackage[hyphens]{url}

\usepackage{adjustbox}
\usepackage{tikz}
\usepackage{pgfplots}
\usetikzlibrary{arrows.meta,positioning,calc,shapes.geometric,fit,backgrounds}
\pgfplotsset{compat=1.18}

\definecolor{ink}{HTML}{0F172A}
\definecolor{navy}{HTML}{163866}
\definecolor{cerulean}{HTML}{0284C7}
\definecolor{ceruleandk}{HTML}{0369A1}
\definecolor{teal}{HTML}{0F766E}
\definecolor{teallt}{HTML}{14B8A6}
\definecolor{emerald}{HTML}{15803D}
\definecolor{amber}{HTML}{D97706}
\definecolor{amberdk}{HTML}{B45309}
\definecolor{crimson}{HTML}{DC2626}
\definecolor{crimsondk}{HTML}{B91C1C}
\definecolor{indigo}{HTML}{4338CA}
\definecolor{slate}{HTML}{475569}
\definecolor{muted}{HTML}{64748B}
\definecolor{tint}{HTML}{F8FAFC}
\definecolor{bluetint}{HTML}{EFF6FF}
\definecolor{tealtint}{HTML}{F0FDFA}
\definecolor{ambertint}{HTML}{FFFBEB}
\definecolor{rosetint}{HTML}{FEF2F2}
\definecolor{indigotint}{HTML}{EEF2FF}
\definecolor{rulecol}{HTML}{CBD5E1}
\definecolor{gridcol}{HTML}{E2E8F0}

\usepackage[colorlinks=true,linkcolor=navy,citecolor=navy,urlcolor=navy]{hyperref}
\hypersetup{
  pdftitle={Boosting FP64 Linear Algebra on Intel Xeon with AMX via the Ozaki-II Scheme},
  pdfauthor={Huanyu Zhang},
}
\makeatletter
\g@addto@macro\UrlSpecials{\do\:{\Url@colon}}
\def\Url@colon{\mathord{\mathchar`\:}\@ifnextchar/{\Url@slashone}{}}
\def\Url@slashone/{\@ifnextchar/{\Url@slashtwo}{\mathbin{\mathchar`\/}}}
\def\Url@slashtwo/{\mathord{\mathchar`\/}\mathopen{\mathchar`\/}}
\makeatother
\providecommand{\doi}[1]{DOI~\href{https://doi.org/#1}{\nolinkurl{#1}}}

\setlist[itemize]{leftmargin=1.5em}
\setlist[enumerate]{leftmargin=1.5em}
\makeatletter
\newcommand{\FloatBarrier}{\par\ifx\@deferlist\@empty\else\ifdim\pagetotal>\z@\newpage\fi\fi}
\makeatother

\pgfplotsset{
  paper axis/.style={
    axis line style={slate, line width=0.6pt},
    tick style={slate, line width=0.5pt},
    xtick pos=bottom,
    ytick pos=left,
    major grid style={gridcol, line width=0.45pt},
    xlabel style={text=ink, font=\sffamily\scriptsize\bfseries},
    ylabel style={text=ink, font=\sffamily\scriptsize\bfseries},
    tick label style={text=slate, font=\sffamily\scriptsize},
  }
}

\begin{document}

\begin{center}
  {\Large\bfseries
    Boosting FP64 Linear Algebra on Intel Xeon\\[2pt]
    with AMX via the Ozaki-II Scheme\par}
  \vspace{8pt}
  {\large Huanyu Zhang\par}
  \vspace{3pt}
  {\small
    Department of Physics, The University of Tokyo, Hongo, Tokyo 113-0033, Japan\\[1pt]
    \texttt{zhang@dyn.phys.s.u-tokyo.ac.jp}\par}
\end{center}

\begin{abstract}
\noindent
Dense linear algebra on Intel Xeon processors has long relied on AVX-512 for double-precision (FP64) arithmetic.
A dual-socket server with two 32-core Xeon Gold 6548Y+ processors peaks at 5.12~TFLOPS at the 2.50~GHz base clock, of which oneMKL sustains 4.05~TFLOPS at order 16k.
Since Sapphire Rapids, each core also carries Intel Advanced Matrix Extensions (AMX), which run INT8 products at $64\times$ the FP64 rate but offer no native FP64 support.
The Ozaki-II scheme can bridge this gap: it decomposes an FP64 product into $s$ exact INT8 products modulo coprime integers, which AMX can compute directly, and recovers the result via the Chinese Remainder Theorem (CRT), for an ideal speedup of $4\times$ at $s = 16$.
In practice, however, scaling, modular reduction, CRT reconstruction, and data movement weigh heavily beside Xeon's already strong FP64 units.
We therefore present \texttt{Intel-AMX-Ozaki-FP64}, a highly optimized open-source library built around a fused in-core \texttt{AMX$\|$AVX-512} loop, hand-written in assembly, that runs Barrett modular reduction on the vector units while AMX multiplies.
Because the reduction then costs so little, we can repeat it throughout a product and keep intermediate results in INT8, which, together with cache-aware blocking, improves cache locality, so AMX waits less for data.
As a result, on two sockets (64 cores) at order 16k, real DGEMM reaches 12.99~TFLOPS at $s = 16$ ($3.21\times$ oneMKL) and complex ZGEMM with the 2M algorithm reaches 22.86~TFLOPS at $s = 18$ ($5.05\times$), matching or exceeding oneMKL accuracy on well-scaled inputs.
LU and Cholesky solvers built on these products sustain 8.47 and 8.57~TFLOPS in full precision at order 64k ($3.75\times$ and $3.09\times$ oneMKL). On well-conditioned systems, factoring in BF16 on AMX and refining in FP64 raises this to 23.97 and 31.55~TFLOPS ($10.52\times$ and $11.36\times$).
With less than half the workspace memory, matrix products still keep at least 95\% of their throughput.
\end{abstract}

\section{Introduction}
\label{sec:intro}

Dense double-precision (FP64) matrix multiplications and factorizations sit at the core of scientific computing, from linear solvers to electronic-structure and nonequilibrium Green's-function simulations~\cite{schuler2020nessi,kunzel2026nessi2}.
On x86 server processors, vector throughput has long grown by widening one-dimensional SIMD from 128 to 512 bits, and it therefore obeys \emph{operand-width-proportional scaling}: halving the operand width doubles the elements per vector and roughly doubles throughput, so narrowing from FP64 to INT8 yields only about $8\times$.
For FP64 itself, two 512-bit fused multiply-add (FMA) pipelines per core issue 32 FLOPs/cycle, which gives a dual-socket 64-core Emerald Rapids Intel Xeon Gold 6548Y+ server a theoretical AVX-512 register peak of 5.12~TFLOPS at its official 2.50~GHz base clock.
In practice, Intel oneMKL~\cite{onemkl2025} sustains 4.05~TFLOPS in DGEMM at order 16k, which stands for 16,384 throughout this paper.

Starting with Sapphire Rapids and Emerald Rapids, however, every core of Intel's performance-core (P-core) Xeon processors also contains a dedicated matrix accelerator, Intel Advanced Matrix Extensions (AMX), which is analogous to NVIDIA Tensor Cores~\cite{choquette2018volta,markidis2018tensor} and Arm's Scalable Matrix Extension (SME)~\cite{arm2022sme,remke2024sme,deng2026sme} and delivers far higher throughput than AVX-512.
Like those matrix engines, AMX breaks past operand-width-proportional scaling, and it does so in its dedicated tile matrix multiply unit (TMUL), or \emph{matrix unit} for short: one instruction multiplies two whole tiles instead of combining two vectors lane by lane.
TMUL executes 2,048 signed INT8 operations/cycle per core, $64\times$ the FP64 vector rate rather than $8\times$.
Across the 64 cores of two sockets, this amounts to 327.7~TOPS at the 2.50~GHz base clock.
AMX is designed primarily for machine-learning training and inference, however, and perhaps because of this very focus, it supports only low-precision formats and offers no native FP64 arithmetic, so each core's highest-throughput compute unit sits idle during FP64 workloads.

The Ozaki-II scheme~\cite{ozaki2025ozaki2} makes it possible to convert this idle integer matrix throughput into efficient FP64 arithmetic.
To compute $C = AB$, it scales each row of $A$ and column of $B$ by powers of two, truncates the entries to integers, computes $s$ exact INT8 matrix products modulo pairwise-coprime integers at most 256, and finally reconstructs the exact integer product via the Chinese Remainder Theorem (CRT) before one final rounding.
Work grows linearly in $s$ rather than quadratically as in the earlier Ozaki-I slicing scheme~\cite{ozaki2012,ootomo2024}, and $s = 16$ already matches or exceeds native FP64 accuracy on well-scaled inputs.
However, unlike some GPUs with minimal native FP64 hardware, such as consumer and client architectures~\cite{rostovskis2026xe2}, a Xeon core already has strong native AVX-512 FP64 pipelines, so the peripheral stages decide whether the scheme pays off.
Without careful pipelining of these stages, implementations that rely on black-box INT8 libraries~\cite{onemkl2025,onednn} or leave the stages unfused~\cite{kouya2026mpoz2,cui2026bf16} can even run slower than native AVX-512.
Among them, modular reduction is tied most closely to the products, because it must visit every INT32 sum that AMX produces.

Our main idea is therefore to run this reduction, in Barrett's form~\cite{barrett1987}, on the AVX-512 units while AMX computes the next products, inside one loop on the same core.
Library-level integer GEMM interfaces cannot do this: they execute the products alone, return full INT32 results, and leave data placement across the cache hierarchy outside the caller's control.
In principle, each sum needs only one reduction, at the very end.
Once the reduction hides behind AMX, however, repeating it along the inner dimension $K$ costs little, and it keeps the intermediate results of $C$ in INT8 instead of INT32.
A larger block of $C$ then fits in L2 beside $B$, and each part of $B$ is in turn reused more often.
Encoding and reconstruction, by contrast, stay outside the loop and must therefore be short.
Section~\ref{sec:design} develops these steps, and Section~\ref{sec:eval} then measures what each contributes.

\input{figures/fig1_headline}

We implement these ideas in \texttt{Intel-AMX-Ozaki-FP64}, a highly optimized open-source library whose results Figure~\ref{fig:headline} summarizes.
Our contributions are threefold:
\begin{itemize}
  \item \emph{Barrett reduction beside AMX.} We measure which AVX-512 instruction classes can run beside active AMX and, on that basis, fuse a three-instruction Barrett reduction into the AMX loop at almost no cost. Hand-written assembly is confined to two compact loops, this one and one that accumulates INT32 sums, while encoding, CRT reconstruction, scheduling, and linear solvers are written in C11 with AVX-512 intrinsics.
  \item \emph{Cache-aware blocking and INT8 residues.} We design a blocking, from one core up to two sockets, that serves $A$ from L1 and keeps $B$ and $C$ together in L2, so the matrix unit waits less for data. Repeating the now cheap reduction many times along $K$ keeps the intermediate results of $C$ in INT8, which lets each core hold a larger block of $C$ in L2. On two sockets (64 cores) at order 16k, real DGEMM thus reaches 12.99~TFLOPS at $s = 16$ ($3.21\times$ oneMKL), 20\% more than a version that keeps INT32 sums in blocks tuned for it, and reads 45\% less from DRAM. The design also carries over to transposes, Schur updates, square orders not used for tuning, and rectangular shapes.
  \item \emph{Real and complex BLAS, linear solvers, and workspace memory management.} The same kernel also lifts complex ZGEMM, computed with two real products instead of four (2M)~\cite{caday2026twom}, to $5.05\times$ oneMKL at $s = 18$ and lower-triangular \texttt{DSYRK} to $2.22$--$2.55\times$. LU and Cholesky solvers start in low precision and escalate only when the residual requires it. At order 64k, they reach $3.09$--$3.75\times$ oneMKL in full precision and $10.52$--$11.36\times$ when low-precision refinement converges. Even with half the workspace memory, products keep at least 95\% of their speed.
\end{itemize}
Finally, Section~\ref{sec:limits} discusses wide-exponent inputs, ill-conditioned LU, six optimizations that did not pay off, and the outlook for Intel's next Xeon.

\section{Background}
\label{sec:background}

\subsection{Evaluation Platform and Compute Units}
\label{sec:platform}

Our evaluation host is a dual-socket Emerald Rapids Intel Xeon Gold 6548Y+ server with 64 physical cores, 32 per socket, and a 2.50~GHz official base clock.
Simultaneous multithreading (SMT) is disabled, and each socket operates under a sustained 250\,W Power Limit~1 (PL1), which also shapes the clock rates we measure in Section~\ref{sec:ablation}.
Each core owns a 48~KiB 12-way L1 data cache (L1d), a 32~KiB L1 instruction cache, and a 2~MiB 16-way private L2 cache, while the 32 cores of a socket share a 60~MiB 15-way L3 cache.
Behind these caches, sixteen 64~GiB DDR5 DIMMs across $2\times 8$ channels provide 1~TiB of memory and sustain roughly 459~GB/s of memory bandwidth in dual-socket non-temporal copy STREAM~\cite{mccalpin1995stream}, or 230.8~GB/s when one socket runs alone.

On the compute side, each core pairs 32 512-bit AVX-512 vector registers (\texttt{ZMM0}--\texttt{ZMM31}, 2~KiB total) with eight 1~KiB AMX tile registers (\texttt{TMM0}--\texttt{TMM7}, up to $16\times 64$ bytes each), which feed a dedicated tile matrix multiply unit (TMUL).
Appendix~\ref{sec:isa} lists the main AMX and AVX-512 instructions used in this work, with their latencies and issue intervals.
One \texttt{TDPBSSD} performs 32,768 signed INT8 operations and issues every 16 cycles, which gives 2,048 operations/cycle per core, $64\times$ the 32 FP64 FLOPs/cycle of the two FMA units.
It is this long interval that makes our approach possible: while the matrix unit works on one \texttt{TDPBSSD}, a single 512-bit vector pipe can issue up to 16 instructions of its own.

\subsection{The Ozaki-II Scheme}
\label{sec:ozaki}

For $A \in \mathbb{R}^{M \times K}$ and $B \in \mathbb{R}^{K \times N}$, Ozaki-II~\cite{ozaki2025ozaki2,uchino2026error} scales row $i$ of $A$ by $2^{\sigma_i^A}$ and column $j$ of $B$ by $2^{\sigma_j^B}$, and then truncates the entries to integers $\tilde{A}_{ik}$ and $\tilde{B}_{kj}$ whose exact inner products satisfy
\begin{equation}
  \left|\sum_{k=1}^{K} \tilde{A}_{ik} \tilde{B}_{kj}\right|
  < \frac{M_{\mathrm{prod}}}{2},
  \qquad
  M_{\mathrm{prod}} = \prod_{t=0}^{s-1} m_t,
  \label{eq:crt_bound}
\end{equation}
for $s$ pairwise-coprime moduli $m_0,\dots,m_{s-1} \le 256$.
Whenever Eq.~(\ref{eq:crt_bound}) holds, CRT reconstruction recovers the exact integer product $\hat{S} = \tilde{A}\tilde{B}$ without wrap-around.
The only numerical errors are therefore those of truncating the scaled inputs to integers and of the single final FP64 rounding.
To meet the bound cheaply, default \texttt{fast} scaling~\cite{ozaki2025ozaki2,kawakami2026} uses Cauchy--Schwarz and sets shifts directly from Euclidean row and column norms, $\sigma_i^A = \lfloor \tfrac{1}{2}\beta_{\mathrm{bits}} - \log_2 \|A_{i,:}\|_2 \rfloor$ and analogously for $\sigma_j^B$, with bit budget $\beta_{\mathrm{bits}} < \log_2(M_{\mathrm{prod}}/2)$.
Since truncation never increases a norm, the budget needs no further rounding headroom.
This runs in $\mathcal{O}(MK + KN)$ time with no extra matrix product; for wide-exponent matrices, optional \texttt{accu} scaling~\cite{ozaki2025ozaki2,uchino2025gemmul8} instead runs one auxiliary INT8 product on entry magnitudes to tighten the shifts.

Each Ozaki-II product executes in three distinct phases, whose compute and memory structures dictate our in-core design.
First, \emph{scaling and encoding} takes $\mathcal{O}(s(MK + KN))$ work.
It computes row and column shifts, checks exponent ranges, truncates scaled entries to signed integers, and then reduces them modulo each $m_t$ into centered INT8 residues $A^{(t)}, B^{(t)} \in [-\lfloor m_t/2\rfloor,\allowbreak\, \lceil m_t/2\rceil - 1]$.
To protect accuracy, the library also has an exponent-range guard: if the exponents in any row of $A$ or column of $B$ span 36 bits or more (the default threshold, controlled by \texttt{OZAKI\_MAX\_ROW\_SPREAD}), the call falls back to an internal AVX-512 FP64 kernel before it writes any output.
An input that contains \texttt{NaN} or \texttt{Inf}, by contrast, is rejected with an error and $C$ is left untouched. Under \texttt{LD\_PRELOAD}, the call is then forwarded to the host BLAS.
Otherwise, encoding packs those INT8 residues directly into AMX's interleaved $16\times 64$ and $64\times 16$ tile layouts.

Second, \emph{modular multiplication and reduction} dominates at $\mathcal{O}(sMNK)$ work, evaluating $s$ exact INT32 products $P^{(t)} = A^{(t)} B^{(t)}$ via \texttt{TDPBSSD}.
Here, INT32 accumulation cannot overflow whenever
\begin{equation}
  K \le \left\lfloor \frac{2^{31} - 1}{128^2} \right\rfloor = 131{,}071,
  \label{eq:k_bound}
\end{equation}
which we verified directly on AMX.
Reducing each INT32 accumulator then produces a residue $R^{(t)} = P^{(t)} \bmod m_t \in [0, m_t - 1]$, which fits in one unsigned byte. We call it an INT8 residue for short.
Moreover, because congruence modulo $m_t$ distributes over sums along $K$, reduction may run either once after full-$K$ accumulation or at any point along $K$, the property exploited in Section~\ref{sec:cache}.

Third, \emph{CRT reconstruction} takes $\mathcal{O}(sMN)$ work, combining the $s$ residue bytes via precomputed $M_t = M_{\mathrm{prod}}/m_t$ and $w_t \equiv M_t^{-1} \pmod{m_t}$:
\begin{equation}
  \hat{S}_{ij} = \left(\sum_{t=0}^{s-1} R^{(t)}_{ij} w_t M_t\right)
  \mathbin{\mathrm{mod}_{\mathrm{sym}}} M_{\mathrm{prod}},
  \qquad
  C_{ij} = \mathrm{fl}\!\left(2^{-(\sigma_i^A + \sigma_j^B)} \hat{S}_{ij}\right).
  \label{eq:crt_recon}
\end{equation}
However, because $M_{\mathrm{prod}}$ spans 109--190 signed bits for $s = 14$--$25$, naive FP64 summation would lose low bits.
Reconstruction therefore works in multi-limb fixed-point arithmetic using 52-bit limbs on AVX-512 Integer FMA (IFMA), centers symmetrically into $(-M_{\mathrm{prod}}/2, M_{\mathrm{prod}}/2)$, and only then rescales in one final rounding (Section~\ref{sec:coexec}).

Following prior work~\cite{ozaki2025ozaki2}, our primary 16-modulus table uses $\mathcal{M}_{16} = \{256, 255, 253, 251, 247, 239, 233,\allowbreak 229, 227, 223, 217, 211, 199, 197, 193, 191\}$.
This sequence provides 124.0 signed bits at $s = 16$ and extends with nine further primes through $s = 25$ at 190.1 signed bits.
We use $s = 16$ for FP64 accuracy because keeping 53 bits of each input and summing $K = 16\text{k}$ products takes about $2 \times 53 + 14 = 120$ bits, and 16 moduli are the fewest that provide them.
Smaller sets, such as $s = 14$ with 108.9 bits, trade accuracy for speed but still suit linear solvers, where iterative refinement restores the lost digits.
The choice of $s$ also sets the speed limit: because peripheral encoding and CRT scale as $\mathcal{O}(s(MK + KN + MN))$ against $\mathcal{O}(sMNK)$ tile products, large-matrix FP64 throughput is bounded by $1/s$ of the INT8 matrix rate.
Dividing AMX's $64\times$ INT8 ratio by $s = 16$ thus gives a $4\times$ theoretical ceiling over native AVX-512 FP64; for complex products, 2M needs two real products instead of four, which raises the ceiling to $2 \times 64/18 \approx 7.1\times$ at $s = 18$.
In absolute terms, the ceiling depends on the clock: under the 250\,W per-socket power limit at order 16k on 64 cores, our production kernel sustains an all-core clock of 2.278~GHz, setting an operating-clock INT8 bound of $(298.6/s)$~TFLOPS, or 18.66~TFLOPS at $s = 16$.

\section{Design}
\label{sec:design}

Our design pursues two goals of equal weight: the matrix unit should rarely wait for data, and the work that can overlap with it should make full use of the vector ports that stay open while AMX runs.
At order 16k, the AMX phase takes 86\% of a call, so every cycle saved there counts.
The two goals also shaped each other.
We first fused the Barrett reduction into the AMX loop. Because it then cost little, we could afford to reduce $C$ many times along $K$ and keep only its INT8 residues, a quarter of the size of INT32 sums, so that much larger blocks stay in L2.
Reducing that often in turn called for an even shorter reduction.
Section~\ref{sec:cache} presents the cache blocking first, because it explains why the reduction runs so often, and Section~\ref{sec:coexec} then presents the fused kernel.
Section~\ref{sec:extensions} applies both to complex products, workspace memory management, and linear solvers.

\subsection{Cache Blocking}
\label{sec:cache}

\input{figures/fig2_tiling_hierarchy}

\begin{table}[!htbp]
\centering
\small
\setlength{\tabcolsep}{3.6pt}
\caption{Blocking parameters at order 16k ($s = 16$, 64 cores).}
\label{tab:tiling_16k}
\begin{tabular}{@{}llllll@{}}
\toprule
Parameter & Value & Data & Size & Location & Determined By \\
\midrule
$m_r \times n_r$ & $32 \times 32$      & INT32 sums of $C$     & 4~KiB    & Tile registers & 8 registers: 4 for $C$, 2 each for $A$ and $B$ \\
$k_c$            & $1024$              & Micro-panel of $A$    & 32~KiB   & L1             & Exact for any INT8 inputs (Section~\ref{sec:coexec}) \\
$n_c$            & $512$               & Panel of $B$          & 512~KiB  & L2             & 16k columns divided across 32 cores \\
$m_c$            & $2752$              & INT8 residues of $C$  & 1.34~MiB & L2             & L2 space left beside $B$ \\
$m_c \times k_c$ & $2752 \times 1024$  & Strip of $A$          & 2.7~MiB  & L3, shared     & $m_c$ and $k_c$ \\
\bottomrule
\end{tabular}
\end{table}

\paragraph{Loop nest.}
Figure~\ref{fig:tiling} shows the loop nest of one call.
Encoding first turns $A$ and $B$ into $s$ pairs of INT8 residue matrices, one pair per modulus.
For each modulus, the cores of a socket then compute $C$ in horizontal strips.
Within a strip, the loops advance along $K$ one slab of $k_c$ elements at a time, and each core updates its own core block of $m_c \times n_c$ elements.
A core block is in turn computed row by row, one $m_r \times n_r$ micro-tile at a time.
One step of a micro-tile issues four \texttt{TDPBSSD} and covers 64 elements along $K$.
Micro-tiles, rows, and slabs are all visited in alternating directions, so that the data used last is the first to be used again.
Finally, after the last modulus, CRT reconstruction combines the $s$ residues of each element into one FP64 number.
As an example, Table~\ref{tab:tiling_16k} lists the sizes at order 16k and what determines each of them.

\paragraph{Data placement.}
A micro-tile uses all eight tile registers.
Four hold its $2 \times 2$ INT32 accumulators, which gives $m_r = n_r = 32$; two hold rows of $A$, and two hold columns of $B$.
The four \texttt{TDPBSSD} of a step take 64 cycles, and every step needs four new operand tiles.
Loaded back to back, tiles arrive every 8.3 cycles from L1 but only about every 20 cycles from L2, so fetching all four from L2 takes longer than the multiplications.
A single-core test confirms this: a step takes 78.6 cycles when both $A$ and $B$ come from L2, but only 64.1 when $A$ comes from L1. We therefore keep $A$ in L1.
One micro-panel of $A$, with $32 \times k_c$ elements, serves all micro-tiles in a row of the core block, while the next one is prefetched into L2.
With $k_c = 1024$ it takes 32~KiB, and the 4~KiB buffer of Section~\ref{sec:coexec} brings the total to 36 of the 48~KiB of L1.
$B$, in contrast, comes from L2 through \texttt{TILELOADDT1}, whose hint says that the data will be reused but need not enter the nearest cache.
A plain \texttt{TILELOADD} would bring $B$ into L1 as well, where it competes with $A$, and lowers the throughput of a whole call at order 16k by 22\%.

The nest thus follows Goto's layered blocking~\cite{goto2008}, with two main differences.
First, $A$ and $B$ swap places: a micro-panel of $A$ stays in L1, and a panel of $B$ stays in L2.
Second, $C$ must stay in L2 as well.
FP64 GEMM does not need this, because it touches a micro-tile of $C$ only once every few thousand cycles.
Here, however, the matrix unit finishes one slab of a micro-tile in about a thousand cycles, and its INT32 sums take 4~KiB.
To keep the matrix units busy, 64 cores would have to move them to and from DRAM at a bandwidth of more than 1~TB/s, while the machine sustains 459~GB/s, so L2 has to hold $C$ next to $B$.
Standard integer GEMM interfaces~\cite{onemkl2025,onednn}, by contrast, return those INT32 products in full. At order 16k and $s = 16$, that means writing 16~GiB to DRAM and reading them back for the reduction.

\paragraph{Core-block height and INT8 residues.}
A core block has a width and a height. The width $n_c$ follows from how the cores divide the work: they share the columns of $C$ evenly, and each core takes at most 512 at a time, so wider matrices take several passes over the columns. What has to be balanced is the core-block height $m_c$, that is, how many rows of micro-tiles the block should hold.
When the matrices are large, $B$ does not fit in L3. For every core block, a core then has to read the $K \times n_c$ part of $B$ (the dashed column in Figure~\ref{fig:tiling}b) from DRAM again. A larger $m_c$ divides the rows that a socket computes into fewer core blocks, so $B$ is read fewer times.
At order 16k, for example, $B$ takes 256~MiB per modulus, more than four times the size of L3, and each core block reads 8~MiB of it. For the 8192 rows of a socket, a core repeats this 8 times at $m_c = 1024$, but only 3 times at $m_c = 2752$.
Each of these reads is costly. Timed inside full calls at order 16k, the first row of micro-tiles in a core block, which reads the panel from DRAM, takes 462 cycles per step on average, while the later rows read the same panel from L2 and take only 74.3.
Software prefetching could in principle bring the panel in earlier, but in our tests it made the product slower (Section~\ref{sec:limits}).
Yet the block cannot be too tall, because it has to share the 2~MiB of L2 with the panel of $B$. Beyond that size the two evict each other, and DRAM reads rise again.
The block should therefore be as tall as L2 allows.

How tall that is depends on the size of $C$.
The usual choice is to keep INT32 partial sums until the accumulation ends.
In the end, however, Ozaki-II needs only the residue of $C$ modulo $m_t$. None of our moduli exceeds 256, so this residue always lies between 0 and 255 and fits in one unsigned byte (UINT8). Moreover, reducing a sum along the way does not change its final residue.
We can therefore reduce $C$ after every slab and keep only INT8 residues, so that the same space holds four times as many rows.
At order 16k, for example, the panel of $B$ takes 512~KiB of the 2~MiB of L2, and another 160~KiB is set aside for other data, which leaves 1376~KiB for $C$. With INT32 partial sums, $m_c$ could be at most about 700, but with INT8 residues it reaches 2752 (Table~\ref{tab:tiling_16k}).
Below, we call the version that keeps INT32 partial sums the \emph{INT32 design} and use its best slab length, 640. Sections~\ref{sec:dgemm_eval} and~\ref{sec:ablation} compare the two.

\paragraph{Cores and sockets.}
So far we have looked at a single core. When many cores work together, the aim is still to keep data close to the core that uses it.
The cores that compute a strip together take different columns, so each keeps its own panel of $B$ in its private L2, while the slab of $A$ that they all use ($m_c \times k_c$) sits in the shared L3.
At order 16k, for example, the 32 cores of a socket share one strip, and each slab of $A$ takes 2.7~MiB.
The two sockets follow the same idea: each computes half of the rows of $C$ and keeps its own encoded copy of $B$ in local memory, so no operand crosses the link between the sockets while AMX runs.
$B$ is encoded once and written to both memories.

The cores of a socket need not all share one strip.
The library can also divide them into $p_m$ groups, where each group takes different rows and the cores inside a group take different columns.
It estimates how much data each division reads from DRAM and picks the smallest amount that still keeps every core block in L2.
Order 8192, for example, uses two groups of 16 cores, and order 4096 four groups of 8.
The estimate is not always right, however. At order 16k, for example, it favors two groups, but in our test they did not read less from DRAM, and one group ran slightly faster (12.79 against 12.70~TFLOPS). The library therefore uses one group for square products between about 11k and 16k. Larger products are first cut into outer blocks (Section~\ref{sec:extensions}), and the choice is made for each block.
Small or shallow products gain little from taller blocks and keep INT32 partial sums.\footnote{Products keep INT32 partial sums when the per-socket, per-modulus footprint of $A$ and $B$ is at most 20~MiB, or when $K < 2048$.}

\paragraph{Cost of frequent reduction.}
INT8 residues come at a price, however: many more reductions.
Each element of $C$ is now reduced after every slab instead of once at the end, $K/k_c$ times in all, or 16 times at order 16k.
Timed alone on 64 cores, these reductions take 92~ms even with the fast Barrett reduction of Section~\ref{sec:coexec}, about a seventh of a call.
Yet this time can be hidden: the fused kernel of the next section runs the reductions beside AMX, where they take little extra time.

\subsection{Fused AMX--AVX-512 Kernel}
\label{sec:coexec}

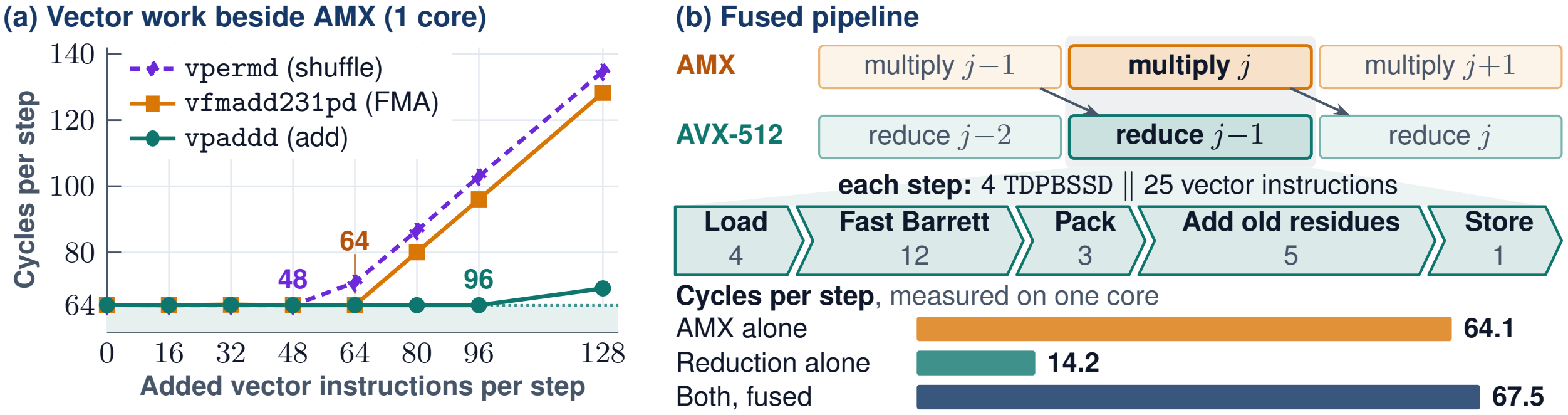
\begin{figure}[!t]
\centering
\definecolor{cobalt}{HTML}{1D4ED8}
\definecolor{violet}{HTML}{6D28D9}
\begin{tikzpicture}[x=1mm, y=1mm, font=\sffamily\fontsize{9}{10.0}\selectfont, text=ink]

  \node[anchor=west, inner sep=0pt, font=\sffamily\fontsize{9.5}{10.5}\selectfont\bfseries, text=navy] at (0,41.4)
    {(a) Vector work beside AMX (1 core)};
  \begin{axis}[
    at={(11mm,8.4mm)}, anchor=south west,
    scale only axis,
    width=54mm, height=30.0mm,
    xmin=0, xmax=132,
    ymin=56, ymax=142,
    xtick={0,16,32,48,64,80,96,128},
    ytick={64,80,100,120,140},
    xlabel={Added vector instructions per step},
    ylabel={Cycles per step},
    xlabel style={font=\sffamily\fontsize{9}{10.0}\selectfont\bfseries, text=slate, yshift=3pt},
    ylabel style={font=\sffamily\fontsize{9}{10.0}\selectfont\bfseries, text=slate, yshift=-4pt},
    tick label style={font=\sffamily\fontsize{9}{10.0}\selectfont, text=ink},
    axis line style={slate, line width=0.65pt},
    tick style={slate, line width=0.55pt},
    axis lines*=left,
    grid=major,
    major grid style={gridcol, line width=0.45pt},
    legend style={
      at={(0.03,1.0)}, anchor=north west,
      draw=none, fill=white, inner xsep=1.5pt, inner ysep=0.5pt,
      font=\sffamily\fontsize{9}{10.0}\selectfont, text=ink,
      row sep=-1pt,
    },
    legend image post style={xscale=0.8},
    legend cell align={left},
    clip=false,
  ]
    \fill[teal!11] (axis cs:0,56) rectangle (axis cs:132,64);
    \draw[teal!80, densely dotted, line width=0.8pt] (axis cs:0,64) -- (axis cs:132,64);

    \addplot[violet, line width=1.25pt, densely dashed, mark=diamond*, mark size=2.1pt] coordinates {
      (0,64.06) (16,64.03) (32,64.03) (48,64.03) (64,70.89) (80,86.60) (96,102.98) (128,134.75)
    };
    \addlegendentry{\texttt{vpermd} (shuffle)}

    \addplot[amber, line width=1.25pt, mark=square*, mark size=1.8pt] coordinates {
      (0,64.06) (16,64.03) (32,64.20) (48,64.03) (64,64.05) (80,80.04) (96,96.04) (128,128.29)
    };
    \addlegendentry{\texttt{vfmadd231pd} (FMA)}

    \addplot[teal, line width=1.25pt, mark=*, mark size=1.8pt] coordinates {
      (0,64.06) (16,64.03) (32,64.16) (48,64.03) (64,64.05) (80,64.03) (96,64.03) (128,69.11)
    };
    \addlegendentry{\texttt{vpaddd} (add)}

    \node[anchor=south, font=\sffamily\fontsize{9}{10.0}\selectfont\bfseries, text=violet, inner sep=0.8pt]
      at (axis cs:48,68) {48};
    \node[anchor=south, font=\sffamily\fontsize{9}{10.0}\selectfont\bfseries, text=amberdk, inner sep=0.8pt]
      at (axis cs:64,79.5) {64};
    \draw[amberdk!75, line width=0.55pt] (axis cs:64,79.5) -- (axis cs:64,67.5);
    \node[anchor=south, font=\sffamily\fontsize{9}{10.0}\selectfont\bfseries, text=teal, inner sep=0.8pt]
      at (axis cs:96,68) {96};
  \end{axis}

  \node[anchor=west, inner sep=0pt, font=\sffamily\fontsize{9.5}{10.5}\selectfont\bfseries, text=navy] at (71.0,41.4)
    {(b) Fused pipeline};

  \fill[slate!9, rounded corners=1.8pt] (112.18,25.7) rectangle (138.62,39.6);
  \node[inner sep=0pt, anchor=west, text=amberdk, font=\sffamily\fontsize{9}{10.0}\selectfont\bfseries] at (71.00,36.35) {\vphantom{(g}AMX};
  \node[inner sep=0pt, anchor=west, text=teal, font=\sffamily\fontsize{9}{10.0}\selectfont\bfseries] at (71.00,28.95) {\vphantom{(g}AVX-512};
  \fill[amber!9, rounded corners=1.4pt] (86.20,34.1) rectangle (111.73,38.6);
  \draw[amber!55, line width=0.6pt, rounded corners=1.4pt] (86.20,34.1) rectangle (111.73,38.6);
  \node[inner sep=0pt, anchor=center, text=slate] at (98.97,36.35) {\vphantom{(g}multiply $j{-}1$};
  \fill[teal!9, rounded corners=1.4pt] (86.20,26.7) rectangle (111.73,31.2);
  \draw[teal!55, line width=0.6pt, rounded corners=1.4pt] (86.20,26.7) rectangle (111.73,31.2);
  \node[inner sep=0pt, anchor=center, text=slate] at (98.97,28.95) {\vphantom{(g}reduce $j{-}2$};
  \fill[amber!22, rounded corners=1.4pt] (112.63,34.1) rectangle (138.17,38.6);
  \draw[amber!100, line width=0.9pt, rounded corners=1.4pt] (112.63,34.1) rectangle (138.17,38.6);
  \node[inner sep=0pt, anchor=center, text=ink, font=\sffamily\fontsize{9}{10.0}\selectfont\bfseries] at (125.40,36.35) {\vphantom{(g}multiply $j$};
  \fill[teal!22, rounded corners=1.4pt] (112.63,26.7) rectangle (138.17,31.2);
  \draw[teal!100, line width=0.9pt, rounded corners=1.4pt] (112.63,26.7) rectangle (138.17,31.2);
  \node[inner sep=0pt, anchor=center, text=ink, font=\sffamily\fontsize{9}{10.0}\selectfont\bfseries] at (125.40,28.95) {\vphantom{(g}reduce $j{-}1$};
  \fill[amber!9, rounded corners=1.4pt] (139.07,34.1) rectangle (164.60,38.6);
  \draw[amber!55, line width=0.6pt, rounded corners=1.4pt] (139.07,34.1) rectangle (164.60,38.6);
  \node[inner sep=0pt, anchor=center, text=slate] at (151.83,36.35) {\vphantom{(g}multiply $j{+}1$};
  \fill[teal!9, rounded corners=1.4pt] (139.07,26.7) rectangle (164.60,31.2);
  \draw[teal!55, line width=0.6pt, rounded corners=1.4pt] (139.07,26.7) rectangle (164.60,31.2);
  \node[inner sep=0pt, anchor=center, text=slate] at (151.83,28.95) {\vphantom{(g}reduce $j$};
  \draw[-{Stealth[length=1.7mm,width=1.2mm]}, slate, line width=0.75pt] (109.53,34.1) -- (115.83,31.2);
  \draw[-{Stealth[length=1.7mm,width=1.2mm]}, slate, line width=0.75pt] (135.97,34.1) -- (142.27,31.2);

  \fill[teal!8] (112.63,25.7) -- (138.17,25.7) -- (162.90,21.6) -- (71.0,21.6) -- cycle;
  \node[inner sep=0pt, anchor=center, text=ink] at (117.80,23.75) {\vphantom{(g}\textbf{each step:} 4 \texttt{TDPBSSD} $\parallel$ 25 vector instructions};
  \fill[teal!15] (71.00,14.40) -- (82.85,14.40) -- (84.55,18.00) -- (82.85,21.60) -- (71.00,21.60) -- cycle;
  \draw[teal, line width=0.8pt, line join=round] (71.00,14.40) -- (82.85,14.40) -- (84.55,18.00) -- (82.85,21.60) -- (71.00,21.60) -- cycle;
  \node[inner sep=0pt, anchor=center, text=ink, font=\sffamily\fontsize{9}{10.0}\selectfont\bfseries] at (77.43,19.75) {\vphantom{(g}Load};
  \node[inner sep=0pt, anchor=center, text=slate] at (77.43,16.25) {\vphantom{(g}4};
  \fill[teal!15] (83.85,14.40) -- (106.07,14.40) -- (107.77,18.00) -- (106.07,21.60) -- (83.85,21.60) -- (85.55,18.00) -- cycle;
  \draw[teal, line width=0.8pt, line join=round] (83.85,14.40) -- (106.07,14.40) -- (107.77,18.00) -- (106.07,21.60) -- (83.85,21.60) -- (85.55,18.00) -- cycle;
  \node[inner sep=0pt, anchor=center, text=ink, font=\sffamily\fontsize{9}{10.0}\selectfont\bfseries] at (96.26,19.75) {\vphantom{(g}Fast Barrett};
  \node[inner sep=0pt, anchor=center, text=slate] at (96.26,16.25) {\vphantom{(g}12};
  \fill[teal!15] (107.07,14.40) -- (118.93,14.40) -- (120.63,18.00) -- (118.93,21.60) -- (107.07,21.60) -- (108.77,18.00) -- cycle;
  \draw[teal, line width=0.8pt, line join=round] (107.07,14.40) -- (118.93,14.40) -- (120.63,18.00) -- (118.93,21.60) -- (107.07,21.60) -- (108.77,18.00) -- cycle;
  \node[inner sep=0pt, anchor=center, text=ink, font=\sffamily\fontsize{9}{10.0}\selectfont\bfseries] at (114.30,19.75) {\vphantom{(g}Pack};
  \node[inner sep=0pt, anchor=center, text=slate] at (114.30,16.25) {\vphantom{(g}3};
  \fill[teal!15] (119.93,14.40) -- (149.55,14.40) -- (151.25,18.00) -- (149.55,21.60) -- (119.93,21.60) -- (121.63,18.00) -- cycle;
  \draw[teal, line width=0.8pt, line join=round] (119.93,14.40) -- (149.55,14.40) -- (151.25,18.00) -- (149.55,21.60) -- (119.93,21.60) -- (121.63,18.00) -- cycle;
  \node[inner sep=0pt, anchor=center, text=ink, font=\sffamily\fontsize{9}{10.0}\selectfont\bfseries] at (136.04,19.75) {\vphantom{(g}Add old residues};
  \node[inner sep=0pt, anchor=center, text=slate] at (136.04,16.25) {\vphantom{(g}5};
  \fill[teal!15] (150.55,14.40) -- (162.90,14.40) -- (164.60,18.00) -- (162.90,21.60) -- (150.55,21.60) -- (152.25,18.00) -- cycle;
  \draw[teal, line width=0.8pt, line join=round] (150.55,14.40) -- (162.90,14.40) -- (164.60,18.00) -- (162.90,21.60) -- (150.55,21.60) -- (152.25,18.00) -- cycle;
  \node[inner sep=0pt, anchor=center, text=ink, font=\sffamily\fontsize{9}{10.0}\selectfont\bfseries] at (158.03,19.75) {\vphantom{(g}Store};
  \node[inner sep=0pt, anchor=center, text=slate] at (158.03,16.25) {\vphantom{(g}1};

  \node[inner sep=0pt, anchor=west, text=ink] at (71.00,12.00) {\vphantom{(g}\textbf{Cycles per step}\textcolor{slate}{, measured on one core}};
  \node[inner sep=0pt, anchor=base west, text=ink] at (71.00,7.80) {\vphantom{(g}AMX alone};
  \fill[amber!80, rounded corners=0.8pt] (96.50,7.4) rectangle (153.00,10.00);
  \node[inner sep=0pt, anchor=base west, text=ink, font=\sffamily\fontsize{9}{10.0}\selectfont\bfseries] at (154.20,7.80) {\vphantom{(g}64.1};
  \node[inner sep=0pt, anchor=base west, text=ink] at (71.00,4.20) {\vphantom{(g}Reduction alone};
  \fill[teal!80, rounded corners=0.8pt] (96.50,3.8) rectangle (109.02,6.40);
  \node[inner sep=0pt, anchor=base west, text=ink, font=\sffamily\fontsize{9}{10.0}\selectfont\bfseries] at (110.22,4.20) {\vphantom{(g}14.2};
  \node[inner sep=0pt, anchor=base west, text=ink] at (71.00,0.60) {\vphantom{(g}Both, fused};
  \fill[navy!85, rounded corners=0.8pt] (96.50,0.2) rectangle (156.00,2.80);
  \node[inner sep=0pt, anchor=base west, text=ink, font=\sffamily\fontsize{9}{10.0}\selectfont\bfseries] at (157.20,0.60) {\vphantom{(g}67.5};
\end{tikzpicture}
\caption{What fits beside AMX, on one core.
(a)~Cycles per step as one class of vector instructions is added to the four \texttt{TDPBSSD}: a step still takes 64 cycles with 64 \texttt{vfmadd231pd}, 48 \texttt{vpermd}, or 96 \texttt{vpaddd}.
(b)~The fused pipeline: while AMX multiplies micro-tile $j$, AVX-512 reduces micro-tile $j{-}1$, which AMX has just finished. The middle row lists the 25 vector instructions of each step with their counts (modulus 255, after the first slab). The bars give cycles per step for the tile products and loads alone (Section~\ref{sec:cache}), the reduction alone (average throughput with data in L1), and both fused.}
\label{fig:coexec}
\end{figure}

\paragraph{Running beside AMX.}
While the matrix unit computes micro-tile $j$, the vector units can reduce micro-tile $j-1$ at the same time, reading its 4~KiB of INT32 sums from a buffer in L1.
Intel's manual recommends such software pipelining, with two buffers that alternate~\cite{intel_opt_manual}.
One is enough for our loop, because it has read all of micro-tile $j-1$ before it stores micro-tile $j$.
This saves 4~KiB of L1, and in a development test the speed stayed within 1\%.

This overlap works only if AMX leaves some execution ports free for the reduction.
A core has two 512-bit pipes, Ports~0 and~5. However, Intel's manual~\cite{intel_opt_manual} says that the core usually closes Port~5, one of its two FMA ports, while AMX runs.
It does not say whether other instructions can still use this port, so we tested it.
We added one class of vector instructions at a time to a step and recorded when the step grew beyond 64 cycles (Figure~\ref{fig:coexec}a).
The result shows that AMX mainly limits multiplications: a step still has room for 64 FMAs, one per cycle, which is half the usual rate.
Shuffles and additions keep much of their capacity: with 48 \texttt{vpermd} or 96 \texttt{vpaddd} added, a step still takes 64 cycles.

\paragraph{Fast Barrett reduction.}
The reduction should be short enough to be hidden behind AMX.
A full Barrett reduction~\cite{barrett1987} accepts any INT32 sum, but takes eleven instructions per vector.
We do not need that range, because each slab starts from zeroed accumulators. The value to reduce is then only one slab's dot product, with $|x| \le 2^{24}$ for $k_c \le 1024$. The residue of the previous slab is added after the reduction, in bytes, so it does not enlarge this range.
Within this range, a \emph{fast Barrett reduction} of three instructions (4~$\mu$ops) is enough.
It follows the idea of Lemire et al.~\cite{lemire2019remainder}, who obtain the remainder directly from the fractional part, without computing the quotient first.
With $H = 2^{16}$ and a precomputed constant $\mu = \mathrm{round}(H^2/m_t)$, it computes
\begin{equation}
  \begin{aligned}
    z &= \bigl(x\mu + \lfloor\mu/2\rfloor\bigr) \bmod H^2 &\qquad& \text{\texttt{vpmulld}, \texttt{vpaddd}} \\
    r &= \bigl\lfloor m_t \lfloor z/H \rfloor / H \bigr\rfloor && \text{\texttt{vpmulhuw}}
  \end{aligned}
  \label{eq:bounded_mod}
\end{equation}
The first two instructions leave the fractional part of $x/m_t$ in $z$, as a 32-bit fixed-point number. Adding $\lfloor\mu/2\rfloor$ leaves room for the rounding error of $\mu$. The third multiplies the upper half of $z$ by $m_t$, which gives the remainder.
It reads that half in place, so no shift is needed.
The result $r$ equals $x \bmod m_t$ for every modulus from 2 to 256, because the error term $E = (m_t\mu - H^2)x + m_t(\lfloor\mu/2\rfloor - (z \bmod H))$ stays in $[0, H^2)$.
The formula also limits how long a slab can be. A slab covers $k_c$ elements along $K$, so a larger $k_c$ gives a larger $|x|$, which magnifies the rounding error of $\mu$.
At $k_c = 1024$, the error is still within bounds, and the residue is exact for arbitrary INT8 operands. Since $k_c$ is a multiple of 64, the next possible value is 1088, where arbitrary INT8 operands already give wrong results for some moduli.
We therefore set $k_c = 1024$. The residues that we multiply are centered and thus smaller, so 1088 would still be safe for them, but longer slabs brought no gain in our tests (Section~\ref{sec:ablation}).

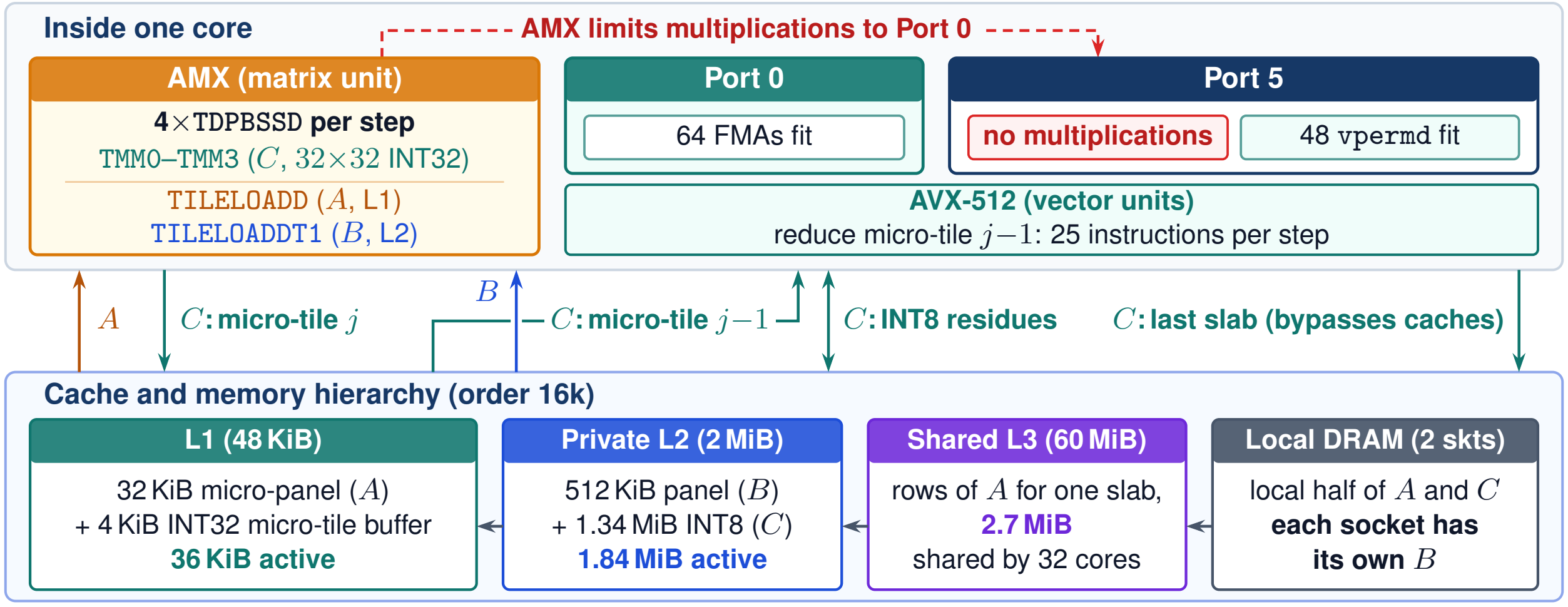
\begin{figure}[!t]
\centering
\definecolor{cobalt}{HTML}{1D4ED8}
\definecolor{violet}{HTML}{6D28D9}
\begin{tikzpicture}[
    x=1mm, y=1mm,
    font=\sffamily\fontsize{9}{10.0}\selectfont,
    text=ink,
    arr/.style={-{Stealth[length=2.0mm,width=1.35mm]}, line width=0.85pt},
    dbl/.style={{Stealth[length=2.0mm,width=1.35mm]}-{Stealth[length=2.0mm,width=1.35mm]}, line width=0.85pt},
]

  \fill[tint, rounded corners=3pt] (0.20,35.20) rectangle (164.80,63.40);
  \draw[rulecol, rounded corners=3pt, line width=0.75pt] (0.20,35.20) rectangle (164.80,63.40);
  \node[inner sep=0pt, anchor=west, text=navy, font=\sffamily\fontsize{9.5}{10.5}\selectfont\bfseries] at (4.20,60.50) {\vphantom{(g}Inside one core};

  \draw[arr, crimson, densely dashed] (40.0,57.6) -- (40.0,60.5) -| (115.7,57.6);
  \node[fill=tint, inner xsep=2.4pt, inner ysep=0.4pt, font=\sffamily\fontsize{9}{10.0}\selectfont\bfseries, text=crimsondk] at (78.5,60.5) {AMX limits multiplications to Port 0};

  \fill[ambertint, rounded corners=2.2pt] (2.80,36.80) rectangle (56.60,57.60);
  \fill[amber!88, rounded corners=1.8pt] (2.80,53.00) rectangle (56.60,57.60);
  \draw[amber, rounded corners=2.2pt, line width=0.9pt] (2.80,36.80) rectangle (56.60,57.60);
  \node[inner sep=0pt, anchor=center, text=white, font=\sffamily\fontsize{9.5}{10.5}\selectfont\bfseries] at (29.70,55.25) {\vphantom{(g}AMX (matrix unit)};
  \node[inner sep=0pt, anchor=center, text=ink, font=\sffamily\fontsize{9}{10.0}\selectfont\bfseries] at (29.70,50.60) {\vphantom{(g}4$\times$\texttt{TDPBSSD} per step};
  \node[inner sep=0pt, anchor=center, text=teal] at (29.70,46.80) {\vphantom{(g}\texttt{TMM0}--\texttt{TMM3} ($C$, $32{\times}32$ INT32)};
  \draw[amber!40, line width=0.5pt] (6.5,44.5) -- (52.9,44.5);
  \node[inner sep=0pt, anchor=center, text=amberdk] at (29.70,42.40) {\vphantom{(g}\texttt{TILELOADD} ($A$, L1)};
  \node[inner sep=0pt, anchor=center, text=cobalt] at (29.70,38.90) {\vphantom{(g}\texttt{TILELOADDT1} ($B$, L2)};

  \fill[tealtint, rounded corners=2.2pt] (59.40,45.40) rectangle (97.20,57.60);
  \fill[teal!90, rounded corners=1.8pt] (59.40,53.00) rectangle (97.20,57.60);
  \draw[teal, rounded corners=2.2pt, line width=0.9pt] (59.40,45.40) rectangle (97.20,57.60);
  \node[inner sep=0pt, anchor=center, text=white, font=\sffamily\fontsize{9.5}{10.5}\selectfont\bfseries] at (78.30,55.25) {\vphantom{(g}Port 0};
  \fill[white, rounded corners=1.6pt] (61.40,46.90) rectangle (95.20,51.50);
  \draw[teal!70, rounded corners=1.6pt, line width=0.7pt] (61.40,46.90) rectangle (95.20,51.50);
  \node[inner sep=0pt, anchor=center, text=ink] at (78.30,49.20) {\vphantom{(g}64 FMAs fit};

  \fill[white, rounded corners=2.2pt] (100.00,45.40) rectangle (162.20,57.60);
  \fill[navy, rounded corners=1.8pt] (100.00,53.00) rectangle (162.20,57.60);
  \draw[navy, rounded corners=2.2pt, line width=0.9pt] (100.00,45.40) rectangle (162.20,57.60);
  \node[inner sep=0pt, anchor=center, text=white, font=\sffamily\fontsize{9.5}{10.5}\selectfont\bfseries] at (131.10,55.25) {\vphantom{(g}Port 5};
  \fill[rosetint, rounded corners=1.6pt] (102.00,46.90) rectangle (129.40,51.50);
  \draw[crimson, rounded corners=1.6pt, line width=0.7pt] (102.00,46.90) rectangle (129.40,51.50);
  \node[inner sep=0pt, anchor=center, text=crimsondk, font=\sffamily\fontsize{9}{10.0}\selectfont\bfseries] at (115.70,49.20) {\vphantom{(g}no multiplications};
  \fill[tealtint, rounded corners=1.6pt] (130.80,46.90) rectangle (160.20,51.50);
  \draw[teal!70, rounded corners=1.6pt, line width=0.7pt] (130.80,46.90) rectangle (160.20,51.50);
  \node[inner sep=0pt, anchor=center, text=ink] at (145.50,49.20) {\vphantom{(g}48 \texttt{vpermd} fit};

  \fill[tealtint, rounded corners=1.6pt] (59.40,36.80) rectangle (162.20,44.20);
  \draw[teal, rounded corners=1.6pt, line width=0.75pt] (59.40,36.80) rectangle (162.20,44.20);
  \node[inner sep=0pt, anchor=center, text=teal, font=\sffamily\fontsize{9}{10.0}\selectfont\bfseries] at (110.80,42.30) {\vphantom{(g}AVX-512 (vector units)};
  \node[inner sep=0pt, anchor=center, text=ink] at (110.80,38.70) {\vphantom{(g}reduce micro-tile $j{-}1$: 25 instructions per step};

  \fill[bluetint!55, rounded corners=3pt] (0.20,0.20) rectangle (164.80,24.40);
  \draw[cobalt!50, rounded corners=3pt, line width=0.75pt] (0.20,0.20) rectangle (164.80,24.40);
  \node[inner sep=0pt, anchor=west, text=navy, font=\sffamily\fontsize{9.5}{10.5}\selectfont\bfseries] at (4.20,21.80) {\vphantom{(g}Cache and memory hierarchy (order 16k)};
  \fill[white, rounded corners=2.0pt] (2.80,1.40) rectangle (50.00,19.40);
  \fill[teal!88, rounded corners=1.8pt] (2.80,14.80) rectangle (50.00,19.40);
  \draw[teal, rounded corners=2.0pt, line width=0.8pt] (2.80,1.40) rectangle (50.00,19.40);
  \node[inner sep=0pt, anchor=center, text=white, font=\sffamily\fontsize{9}{10.0}\selectfont\bfseries] at (26.40,17.05) {\vphantom{(g}L1 (48\,KiB)};
  \node[inner sep=0pt, anchor=center, text=ink] at (26.40,11.70) {\vphantom{(g}32\,KiB micro-panel ($A$)};
  \node[inner sep=0pt, anchor=center, text=ink] at (26.40,8.05) {\vphantom{(g}+ 4\,KiB INT32 micro-tile buffer};
  \node[inner sep=0pt, anchor=center, text=teal, font=\sffamily\fontsize{9}{10.0}\selectfont\bfseries] at (26.40,4.40) {\vphantom{(g}36\,KiB active};
  \fill[white, rounded corners=2.0pt] (52.80,1.40) rectangle (88.60,19.40);
  \fill[cobalt!88, rounded corners=1.8pt] (52.80,14.80) rectangle (88.60,19.40);
  \draw[cobalt, rounded corners=2.0pt, line width=0.8pt] (52.80,1.40) rectangle (88.60,19.40);
  \node[inner sep=0pt, anchor=center, text=white, font=\sffamily\fontsize{9}{10.0}\selectfont\bfseries] at (70.70,17.05) {\vphantom{(g}Private L2 (2\,MiB)};
  \node[inner sep=0pt, anchor=center, text=ink] at (70.70,11.70) {\vphantom{(g}512\,KiB panel ($B$)};
  \node[inner sep=0pt, anchor=center, text=ink] at (70.70,8.05) {\vphantom{(g}+ 1.34\,MiB INT8 ($C$)};
  \node[inner sep=0pt, anchor=center, text=cobalt, font=\sffamily\fontsize{9}{10.0}\selectfont\bfseries] at (70.70,4.40) {\vphantom{(g}1.84\,MiB active};
  \fill[white, rounded corners=2.0pt] (91.40,1.40) rectangle (125.00,19.40);
  \fill[violet!88, rounded corners=1.8pt] (91.40,14.80) rectangle (125.00,19.40);
  \draw[violet, rounded corners=2.0pt, line width=0.8pt] (91.40,1.40) rectangle (125.00,19.40);
  \node[inner sep=0pt, anchor=center, text=white, font=\sffamily\fontsize{9}{10.0}\selectfont\bfseries] at (108.20,17.05) {\vphantom{(g}Shared L3 (60\,MiB)};
  \node[inner sep=0pt, anchor=center, text=ink] at (108.20,11.70) {\vphantom{(g}rows of $A$ for one slab,};
  \node[inner sep=0pt, anchor=center, text=violet, font=\sffamily\fontsize{9}{10.0}\selectfont\bfseries] at (108.20,8.05) {\vphantom{(g}2.7\,MiB};
  \node[inner sep=0pt, anchor=center, text=ink] at (108.20,4.40) {\vphantom{(g}shared by 32 cores};
  \fill[white, rounded corners=2.0pt] (127.80,1.40) rectangle (162.20,19.40);
  \fill[slate!92, rounded corners=1.8pt] (127.80,14.80) rectangle (162.20,19.40);
  \draw[slate, rounded corners=2.0pt, line width=0.8pt] (127.80,1.40) rectangle (162.20,19.40);
  \node[inner sep=0pt, anchor=center, text=white, font=\sffamily\fontsize{9}{10.0}\selectfont\bfseries] at (145.00,17.05) {\vphantom{(g}Local DRAM (2 skts)};
  \node[inner sep=0pt, anchor=center, text=ink] at (145.00,11.70) {\vphantom{(g}local half of $A$ and $C$};
  \node[inner sep=0pt, anchor=center, text=ink, font=\sffamily\fontsize{9}{10.0}\selectfont\bfseries] at (145.00,8.05) {\vphantom{(g}each socket has};
  \node[inner sep=0pt, anchor=center, text=ink, font=\sffamily\fontsize{9}{10.0}\selectfont\bfseries] at (145.00,4.40) {\vphantom{(g}its own $B$};
  \draw[arr, slate] (127.8,8.1) -- (125.0,8.1);
  \draw[arr, slate] (91.4,8.1) -- (88.6,8.1);
  \draw[arr, slate] (52.8,8.1) -- (50.0,8.1);

  \draw[arr, amberdk] (8.0,24.4) -- (8.0,35.2);
  \node[inner sep=0pt, anchor=west, text=amberdk] at (9.80,29.80) {\vphantom{(g}$A$};
  \draw[arr, teal] (17.0,35.2) -- (17.0,24.4);
  \node[inner sep=0pt, anchor=west, text=teal, font=\sffamily\fontsize{9}{10.0}\selectfont\bfseries] at (18.60,29.80) {\vphantom{(g}$C$:\,micro-tile $j$};
  \draw[arr, teal] (45.4,24.4) -- (45.4,29.8) -- (84.0,29.8) -- (84.0,35.2);
  \node[fill=white, inner xsep=1.8pt, inner ysep=0pt, font=\sffamily\fontsize{9}{10.0}\selectfont\bfseries, text=teal] at (69.4,29.8) {\vphantom{(g}$C$:\,micro-tile $j{-}1$};
  \draw[white, line width=3.4pt] (54.2,28.30) -- (54.2,31.30);
  \draw[arr, cobalt] (54.2,24.4) -- (54.2,35.2);
  \node[inner sep=0pt, anchor=east, text=cobalt] at (52.50,32.70) {\vphantom{(g}$B$};
  \draw[dbl, teal] (87.2,24.4) -- (87.2,35.2);
  \node[inner sep=0pt, anchor=west, text=teal, font=\sffamily\fontsize{9}{10.0}\selectfont\bfseries] at (88.70,29.80) {\vphantom{(g}$C$:\,INT8 residues};
  \draw[arr, teal] (160.2,35.2) -- (160.2,24.4);
  \node[inner sep=0pt, anchor=east, text=teal, font=\sffamily\fontsize{9}{10.0}\selectfont\bfseries] at (158.70,29.80) {\vphantom{(g}$C$:\,last slab (bypasses caches)};
\end{tikzpicture}
\caption{Data path of one step.
AMX reads $A$ from L1 and $B$ from L2 and leaves the finished micro-tile in a buffer in L1.
Before that, Ports~0 and~5 reduce the previous micro-tile from the same buffer, add its residues of the slab before from L2, and write the result back to L2, or to DRAM in the last slab.
In our tests, multiplications beside AMX ran only on Port~0, while Port~5 still took shuffles and additions.
Sizes are for order 16k and vary with the order.}
\label{fig:backend_arch}
\end{figure}

\paragraph{Fused pipeline.}
Figure~\ref{fig:coexec}(b) shows the fused pipeline. In each step, four \texttt{TDPBSSD} occupy the matrix unit for 64 cycles. The 25 vector instructions that reduce two rows of micro-tile $j-1$ are written right after the first of them: they load the sums, reduce them, pack the residues into bytes, add those of the previous slab, and store the result. With $k_c = 1024$, a slab has 16 steps, which cover all 32 rows.
Since the two sides work on different micro-tiles, neither needs the other's results, and the processor can execute them at the same time.
The reduction is also light: on its own, with data in L1, it completes two rows every 14.2 cycles on average.
Fused with AMX, a step takes 67.5 cycles when the data are in cache, and the matrix unit is busy for 94.8\% of that time.
The clearest evidence comes from modulus 256, which needs no Barrett reduction and only 9 vector instructions: a step takes the same 67.5 cycles. The arithmetic of the fast Barrett reduction is thus almost completely hidden behind AMX.
Tile products and loads alone take 64.1 cycles per step (Section~\ref{sec:cache}), so most of the 3.5 cycles beyond 64 appear only in the full loop. We did not break them down further. One possible cause is the handover between micro-tiles, where the finished sums are stored to L1.
Even when the whole core block sits in L2, reading back the residues of the previous slab adds only 1.9\% per step. With the reduction out of the way, the larger costs come from supplying data (Section~\ref{sec:ablation}).
Figure~\ref{fig:backend_arch} traces the full data path of one step across the core ports, caches, and dual sockets.

\paragraph{Stages outside the loop.}
Encoding and CRT reconstruction are not fused into the AMX loop, because both consist mostly of multiply-adds, and a step has room for at most 64 of them, part of which the multiplications of the reduction already take.
We did try running part of CRT beside AMX, but the AMX phase grew by more than CRT saved (Section~\ref{sec:limits}).
Encoding therefore runs on its own before AMX, and CRT after it. At order 16k, they take 9.5\% and 4.5\% of a call.
Encoding scales the entries, truncates them, reduces them modulo all $s$ moduli, and packs them into AMX tile layout.
With row-major storage, each row of $A$ has its own scale, so the library scans a few rows and encodes them right away, while they are still in cache. $B$ is scaled by columns, so it needs one full pass to find the column norms and a second one to encode.

CRT reconstruction combines the $s$ residues of each element into one FP64 number.
We evaluate Eq.~(\ref{eq:crt_recon}) divided by $M_{\mathrm{prod}}$: the fractions $R^{(t)} w_t / m_t$ are added in fixed point, and only the fractional part of the sum is kept, so multiples of $M_{\mathrm{prod}}$ drop out by themselves. The sum is then centered, multiplied by $M_{\mathrm{prod}}$, and rounded once to FP64.
The fixed-point number needs enough bits to recover the integer exactly. We store it in 52-bit limbs with AVX-512 IFMA: two for $s \le 10$, three for $11 \le s \le 18$, and four for $19 \le s \le 25$.
This leaves at least 15.9 bits beyond $M_{\mathrm{prod}}$, while the rounded weights cost at most 12.3 bits, so the margin is sufficient.

\subsection{Complex Products, Workspace Memory Management, and Linear Solvers}
\label{sec:extensions}

\paragraph{Complex products.}
Complex multiplication requires no new kernel.
A complex product normally takes four real products (4M), and the 3M method takes three~\cite{higham1992,uchino2026complex}.
The 2M method~\cite{caday2026twom} needs only two: for each modulus, it uses a modular square root of $-1$ in place of the imaginary unit.
Such a root does not exist for every modulus, so we use a second table of 18 moduli, $\{241, 233, 229, 221, 205, 197, 193, 181, 173,\allowbreak 157, 149, 137, 113, 109, 101, 97, 89, 73\}$.
These are smaller than the real ones: 16 of them provide only 116.7 signed bits, short of the roughly 121 that a complex sum needs at $K = 16\text{k}$ ($2 \times 53 + \log_2 2K$), while 17 provide 123.2 and 18 provide 129.4.
Since all of them are odd and at most 255, the reduction of Section~\ref{sec:coexec} and the blocking of Section~\ref{sec:cache} apply unchanged.
At order 16k, both products draw from one task queue: a core that finishes its share of the first starts on the second at once, and the cores wait for each other only before CRT.
When the real and imaginary parts of a row of $A$ or a column of $B$ differ sharply in magnitude, the library falls back automatically to 4M.

\paragraph{Workspace memory management.}
The property that shrinks $C$ in L2 also shrinks the workspace.
The workspace holds the encoded $A$ and $B$, with one copy of $B$ per socket, and the residues of $C$: $s(MK + 2KN + MN)$ bytes, or 16~GiB at order 16k.
Because residues can be carried across any boundary along $K$, however, the library can encode $A$ and $B$ one outer chunk of $K$ at a time and let the next chunk continue from the residues of the last.
The fused loop needs no change, and CRT still runs once, at the end.

There are two ways to fit the workspace into a budget.
The first divides the output into outer blocks and computes them one at a time.
Each block needs only its own rows of $A$, columns of $B$, and residues of $C$, so all three shrink. In return, several blocks use the same part of $A$ or $B$, which must be encoded and read more than once.
The second is the one above, dividing $K$ into outer chunks.
It shrinks only $A$ and $B$: the residues of $C$ keep their full size, and between chunks they must be written back to memory and read in again.
The library estimates how much extra encoding and memory traffic each option costs and picks the cheapest one that fits, preferring to keep a local copy of $B$ on each socket.
For real products at order 16k, for example, Balanced only divides the output into four blocks, while the tighter Minimum also divides $K$ into four chunks.
Sharing one copy of $B$ saves more memory but makes both sockets read across the link between them, so real products may do so only under the Compact and Minimum presets or explicit caps of at most 6~GiB, while complex products may do so under any cap.
Table~\ref{tab:presets} lists the four presets.
Because a budget is planned for the AMX path alone, an input that would need the AVX-512 fallback then returns an error instead.

\begin{table}[!htbp]
\centering
\small
\setlength{\tabcolsep}{6.0pt}
\caption{Workspace presets and dual-socket ceilings. Single-socket limits are half these values; Performance is uncapped, though matrices larger than order 16k still partition into outer blocks.}
\label{tab:presets}
\begin{tabular}{@{}lcc@{}}
\toprule
Preset & Real (dual-socket) & Complex (dual-socket) \\
\midrule
Performance & Uncapped & Uncapped \\
Balanced    & 8~GiB    & 18~GiB   \\
Compact     & 5~GiB    & 10~GiB   \\
Minimum     & 3~GiB    & 6~GiB    \\
\bottomrule
\end{tabular}
\end{table}

\paragraph{Linear solvers.}
Linear solvers reuse the same kernel, but on shallower products.
Each round of a blocked factorization first factors the leftmost $n_b$ columns, the panel, and then uses them to update the rest of the matrix.
Most of the time goes into this trailing update, a product whose inner dimension is $n_b$.
As a result, the costs that a deep product spreads over $K$ reappear: at order 16k, CRT takes 41\% of an update with $K = 1024$ but 16\% with $K = 4096$.
We therefore widen the panels as the matrix grows. On 64 cores, the Ozaki-II stages reach $n_b = 4096$ from order 48k, except for Stage~2 LU, which stops at 2048 with its default $s = 10$.

Linear systems can also verify their answer through the residual, so the library starts in low precision, refines in FP64~\cite{carson2018,haidar2018}, and escalates only when needed.
Table~\ref{tab:solver_stages} summarizes the three stages for LU and Cholesky factorizations.
Stages~1 and~2 accept a solution once its High-Performance Linpack (HPL)~\cite{hpl2018} scaled backward error $R_{\mathrm{HPL}} = \|Ax-b\|_\infty / ((\|A\|_\infty\|x\|_\infty + \|b\|_\infty) N\varepsilon)$ with $\varepsilon = 2^{-53}$ falls to 0.01, a default far stricter than the usual HPL threshold of 16.
If the factorization fails or refinement misses this target, the solver escalates automatically, and it skips Stage~1 when the entries of the matrix or of a right-hand side span more than 80 bits.
Stage~3 refines its own solution further if it misses the same target.
Because Stage~3 uses no external BLAS, we also implement its panel factorizations, triangular solves, and row swaps ourselves. Our LU panel is faster than that of oneMKL, so Stage~2 uses it too.
The same kernel also serves lower-triangular \texttt{DSYRK} and the in-place LAPACK routines (\texttt{dgetrf}, \texttt{dgetrs}, \texttt{dpotrf}, \texttt{dpotrs}).

\begin{table}[!htbp]
\centering
\small
\setlength{\tabcolsep}{4.0pt}
\caption{Three-stage escalation for LU and Cholesky linear solvers. Stages~1 and~2 also call oneMKL; Stage~3 does not. FGMRES and PCG denote flexible GMRES and preconditioned conjugate gradients.}
\label{tab:solver_stages}
\begin{tabular}{@{}lll@{}}
\toprule
Stage & Trailing Update & Refinement and Scope \\
\midrule
Stage~1 & AMX-BF16 (\texttt{TDPBF16PS})           & FP64 refinement, then FGMRES (LU) or PCG (Cholesky) if needed \\
Stage~2 & Ozaki-II, $s = 10$ (configurable 6--14) & Same refinement; our own LU panel, oneMKL Cholesky panel \\
Stage~3 & Ozaki-II, $s = 16$                      & Full-precision factorization and solve without an external BLAS \\
\bottomrule
\end{tabular}
\end{table}

\FloatBarrier
\section{Evaluation}
\label{sec:eval}

\subsection{Setup}
\label{sec:setup}

All experiments run on the dual-socket 64-core server of Section~\ref{sec:platform} under AlmaLinux~9.4 (Linux kernel 5.14), with code compiled by Intel ICX~2025.3, threads pinned to physical cores, and each socket capped at 250\,W.
Unless noted otherwise, BLAS tests alternate with Intel oneMKL~2025.3~\cite{onemkl2025} over three rounds of at least 10\,s each, in separate executables, and we report medians. No product in these tests fell back to AVX-512 (Section~\ref{sec:ozaki}).
Core BLAS and Stage-3 solvers link no external BLAS library.
Besides oneMKL, we compare with OpenBLAS~0.3.34~\cite{openblas2026}, which reaches 4.16~TFLOPS at order 16k, close to the 4.05~TFLOPS of oneMKL.

We report three metrics: effective TFLOPS (standard FP64 operation count divided by total wall-clock time, including encoding, CRT, refinement, and residual checks), cycles per step (total core cycles divided by steps; ideal 64, lower is better), and DRAM reads estimated via the off-core counter \texttt{OCR.READS\_TO\_CORE.DRAM} times 64 bytes.
Operating clocks and event counts come from \texttt{perf\_event\_open}, without multiplexing.
We distinguish cold first calls from warm subsequent calls, and formal measurements (the three-round protocol of the previous paragraph, solid markers in Figure~\ref{fig:mechanism}) from short-window screening measurements (hollow markers there).
For linear solvers at order 32k and above, we relax the guard (Section~\ref{sec:ozaki}) from 36 to 48 bits, for the reason given in Section~\ref{sec:limits}.

\subsection{Accuracy}
\label{sec:accuracy}

\begin{figure}[!t]
\centering
\definecolor{cobalt}{HTML}{1D4ED8}
\begin{tikzpicture}[x=1mm,y=1mm,font=\sffamily\fontsize{8.3}{9.6}\selectfont,text=ink]
  \pgfplotsset{panel/.style={
    scale only axis, height=38mm, axis lines=box,
    axis line style={slate, line width=0.7pt}, tick style={slate, line width=0.5pt},
    tick align=outside, tick pos=left, major tick length=1mm, yminorticks=false,
    grid=major, major grid style={gridcol, densely dashed, line width=0.45pt},
    label style={text=slate, font=\sffamily\fontsize{8.3}{9.6}\selectfont\bfseries},
    tick label style={text=slate, font=\sffamily\fontsize{8.3}{9.6}\selectfont},
    legend style={at={(0.985,0.975)}, anchor=north east, draw=none, fill=white, inner sep=1pt, row sep=-1.6pt,
      font=\sffamily\fontsize{8.3}{9.2}\selectfont, text=ink, cells={anchor=west}}}}
  \tikzset{b/.style={inner sep=1pt, font=\sffamily\fontsize{8.3}{9.6}\selectfont\bfseries}}
  \fill[white,rounded corners=3pt] (0,0) rectangle (164,57);
  \draw[rulecol,rounded corners=3pt,line width=0.7pt] (0,0) rectangle (164,57);
  \draw[gridcol,line width=0.65pt] (82,2.4) -- (82,54.6);
  \node[anchor=west,font=\sffamily\fontsize{8.7}{10}\selectfont\bfseries,text=navy] at (2.8,53.4) {(a) Error of the Worst Entry};
  \node[anchor=west,font=\sffamily\fontsize{8.7}{10}\selectfont\bfseries,text=navy] at (84.4,53.4) {(b) Frobenius Error of the Whole Product};

  \begin{semilogyaxis}[panel, at={(15mm,10.6mm)}, anchor=south west, width=50mm, xmin=13.5, xmax=20.5, xtick={14,15,16,18,20}, xticklabels={14,15,16,18,20},
    xlabel={Number of moduli $s$}, ylabel={Scaled error}, ylabel shift=-1.4mm, xlabel shift=-1mm,
    ymin=8e-19, ymax=1.2e-8, ytick={1e-18,1e-16,1e-14,1e-12,1e-10,1e-8}]
    \fill[teal!10] (axis cs:13.5,8e-19) rectangle (axis cs:20.5,2.220446e-16);
    \draw[slate, densely dotted, line width=0.8pt] (axis cs:13.5,2.220446e-16) -- (axis cs:20.5,2.220446e-16);
    \node[b, anchor=west, text=teal] at (axis cs:16.2,1.7e-17) {below $2^{-52}$};
    \addplot[crimsondk, line width=1.3pt, mark=triangle*, mark size=2.2pt, mark options={solid}] coordinates
      {(14,8.927e-10)(15,9.218e-11)(16,1.080e-11)(18,4.848e-14)(20,2.035e-16)};
    \addlegendentry{$\phi=4$}
    \addplot[amber, line width=1.3pt, densely dashed, mark=diamond*, mark size=2.3pt, mark options={solid}] coordinates
      {(14,8.164e-14)(15,7.390e-15)(16,3.800e-16)(18,8.548e-17)(20,8.548e-17)};
    \addlegendentry{$\phi=2$}
    \addplot[teal, line width=1.3pt, dashed, mark=square*, mark size=1.7pt, mark options={solid}] coordinates
      {(14,5.412e-16)(15,2.552e-17)(16,2.934e-18)(18,2.764e-18)(20,2.764e-18)};
    \addlegendentry{$\phi=0.5$}
    \addplot[cobalt, line width=1.3pt, mark=*, mark size=1.9pt, mark options={solid}] coordinates
      {(14,2.867e-16)(15,3.397e-18)(16,3.397e-18)(18,3.397e-18)(20,3.397e-18)};
    \addlegendentry{uniform}
  \end{semilogyaxis}
  \begin{semilogyaxis}[panel, at={(66.4mm,10.6mm)}, anchor=south west, width=12mm, xmin=0, xmax=1, xtick={0.5}, xticklabels={oneMKL}, xmajorgrids=false,
    ymin=8e-19, ymax=1.2e-8, ytick={1e-18,1e-16,1e-14,1e-12,1e-10,1e-8}, yticklabels={}, ytick style={draw=none}]
    \fill[teal!10] (axis cs:0,8e-19) rectangle (axis cs:1,2.220446e-16);
    \draw[slate, densely dotted, line width=0.8pt] (axis cs:0,2.220446e-16) -- (axis cs:1,2.220446e-16);
    \addplot[only marks, mark=pentagon*, mark size=2.5pt, mark options={fill=crimsondk, draw=ink!70, line width=0.45pt}, forget plot] coordinates {(0.80,3.423e-15)};
    \addplot[only marks, mark=pentagon*, mark size=2.5pt, mark options={fill=amber, draw=ink!70, line width=0.45pt}, forget plot] coordinates {(0.20,2.115e-15)};
    \addplot[only marks, mark=pentagon*, mark size=2.5pt, mark options={fill=teal, draw=ink!70, line width=0.45pt}, forget plot] coordinates {(0.60,3.620e-17)};
    \addplot[only marks, mark=pentagon*, mark size=2.5pt, mark options={fill=cobalt, draw=ink!70, line width=0.45pt}, forget plot] coordinates {(0.40,2.777e-17)};
  \end{semilogyaxis}

  \begin{semilogyaxis}[panel, at={(97mm,10.6mm)}, anchor=south west, width=50mm, xmin=13.5, xmax=20.5, xtick={14,15,16,18,20}, xticklabels={14,15,16,18,20},
    xlabel={Number of moduli $s$}, ylabel={Relative error}, ylabel shift=-1.4mm, xlabel shift=-1mm,
    ymin=8e-18, ymax=3.5e-13, ytick={1e-17,1e-16,1e-15,1e-14,1e-13}]
    \fill[teal!10] (axis cs:13.5,8e-18) rectangle (axis cs:20.5,2.220446e-16);
    \draw[slate, densely dotted, line width=0.8pt] (axis cs:13.5,2.220446e-16) -- (axis cs:20.5,2.220446e-16);
    \node[b, anchor=west, text=teal] at (axis cs:18.15,1.3e-16) {below $2^{-52}$};
    \node[b, anchor=north west, text=teal] at (axis cs:16.3,1.9e-13) {0.06--0.07$\times$ oneMKL};
    \node[inner sep=1pt, anchor=north west, text=slate] at (axis cs:16.3,7.6e-14) {at $s=16$, $\phi \le 2$};
    \addplot[crimsondk, line width=1.3pt, mark=triangle*, mark size=2.2pt, mark options={solid}] coordinates
      {(14,4.177e-14)(15,3.976e-15)(16,3.322e-16)(18,3.395e-17)(20,3.393e-17)};
    \addplot[amber, line width=1.3pt, densely dashed, mark=diamond*, mark size=2.3pt, mark options={solid}] coordinates
      {(14,7.539e-15)(15,5.713e-16)(16,5.683e-17)(18,4.300e-17)(20,4.300e-17)};
    \addplot[teal, line width=1.3pt, dashed, mark=square*, mark size=1.7pt, mark options={solid}] coordinates
      {(14,9.297e-15)(15,4.726e-16)(16,4.761e-17)(18,4.682e-17)(20,4.682e-17)};
    \addplot[cobalt, line width=1.3pt, mark=*, mark size=1.9pt, mark options={solid}] coordinates
      {(14,5.941e-15)(15,4.700e-17)(16,4.700e-17)(18,4.700e-17)(20,4.700e-17)};
  \end{semilogyaxis}
  \begin{semilogyaxis}[panel, at={(148.4mm,10.6mm)}, anchor=south west, width=12mm, xmin=0, xmax=1, xtick={0.5}, xticklabels={oneMKL}, xmajorgrids=false,
    ymin=8e-18, ymax=3.5e-13, ytick={1e-17,1e-16,1e-15,1e-14,1e-13}, yticklabels={}, ytick style={draw=none}]
    \fill[teal!10] (axis cs:0,8e-18) rectangle (axis cs:1,2.220446e-16);
    \draw[slate, densely dotted, line width=0.8pt] (axis cs:0,2.220446e-16) -- (axis cs:1,2.220446e-16);
    \addplot[only marks, mark=pentagon*, mark size=2.5pt, mark options={fill=crimsondk, draw=ink!70, line width=0.45pt}, forget plot] coordinates {(0.80,6.273e-16)};
    \addplot[only marks, mark=pentagon*, mark size=2.5pt, mark options={fill=amber, draw=ink!70, line width=0.45pt}, forget plot] coordinates {(0.20,8.924e-16)};
    \addplot[only marks, mark=pentagon*, mark size=2.5pt, mark options={fill=teal, draw=ink!70, line width=0.45pt}, forget plot] coordinates {(0.60,6.457e-16)};
    \addplot[only marks, mark=pentagon*, mark size=2.5pt, mark options={fill=cobalt, draw=ink!70, line width=0.45pt}, forget plot] coordinates {(0.40,6.444e-16)};
  \end{semilogyaxis}
\end{tikzpicture}
\caption{At $s{=}16$, Ozaki-II matches or exceeds oneMKL accuracy for all tested distributions with $\phi \le 2$ ($M{=}N{=}128$, $K{=}16\text{k}$, against IEEE-754 \texttt{\_\_float128}).
Panel~(a) shows the worst entrywise error, scaled by $(|A||B|)_{ij}$, where $\phi{=}4$ drops below $2^{-52}$ at $s{=}20$; panel~(b) shows normwise Frobenius error, reaching the FP64 rounding floor (3--6 $\times\,10^{-17}$) by $s{=}16$ for $\phi \le 2$ and by $s{=}18$ for $\phi{=}4$, with filled pentagons on the right marking native oneMKL on the same matrices.}
\label{fig:accuracy}
\end{figure}
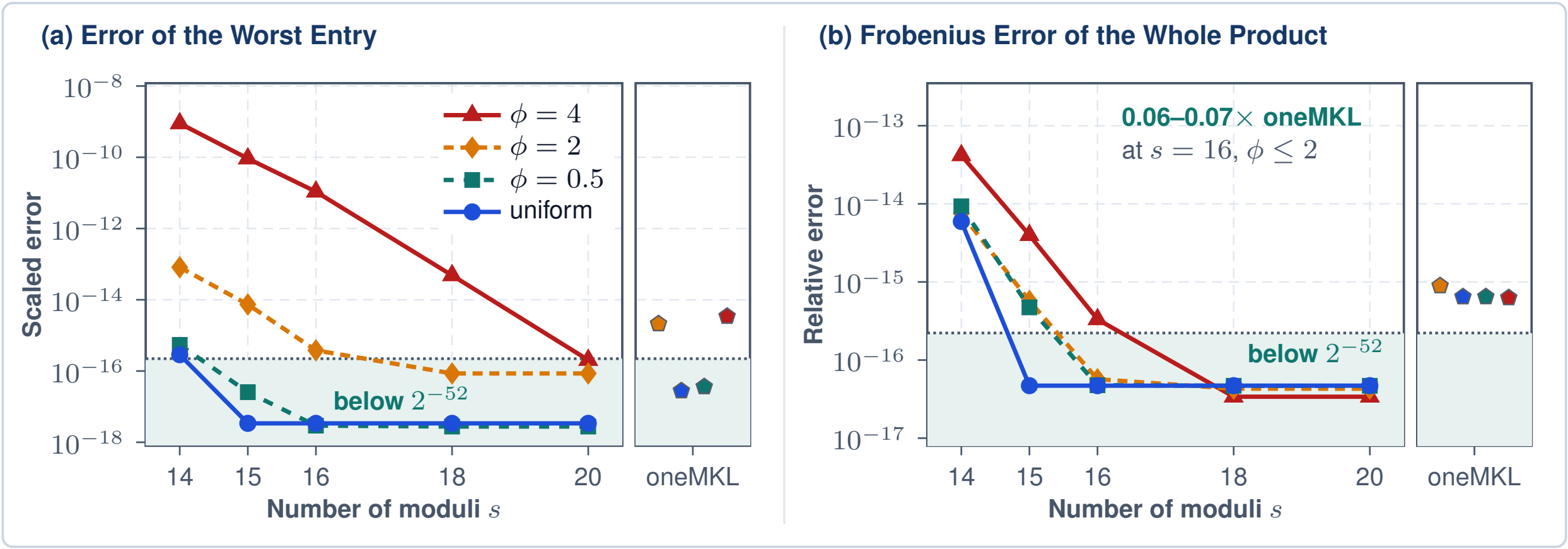

\paragraph{Method.}
As Section~\ref{sec:ozaki} explains, Ozaki-II has only two sources of error: truncating the scaled inputs and rounding once at the end.
This section measures these errors. We first test whether $s = 16$ suffices for FP64 accuracy in real products, and how much accuracy fewer moduli cost, and then turn to inputs whose entries differ widely in size and to complex products.
We compute products with $128 \times 128$ outputs and $K = 16\text{k}$, on inputs drawn either from the uniform distribution $U(-1,1)$ or as $0.5\,U(-1,1)\exp(\phi\,\mathcal{N}(0,1))$, a uniform number times an independent log-normal factor, so that entries differ more in size as $\phi$ grows. Within a row or column, the largest entry is typically about $2^{15}$ times the smallest in magnitude for the uniform distribution, and about $2^{17}$, $2^{28}$, and $2^{48}$ times for $\phi = 0.5$, $2$, and $4$.
Against a quadruple-precision reference $C^{\mathrm{ref}}$ (\texttt{\_\_float128}), we report two errors~\cite{higham2002,abdelfattah2025,uchino2026error}. The relative Frobenius error, $\|C - C^{\mathrm{ref}}\|_F / \|C^{\mathrm{ref}}\|_F$, describes the product as a whole, but can hide a few entries with large errors. We therefore also report the error of the worst entry, $\max_{i,j} |C_{ij} - C^{\mathrm{ref}}_{ij}| / (|A||B|)_{ij}$, where $(|A||B|)_{ij} = \sum_k |A_{ik}||B_{kj}|$ adds up the magnitudes of the products behind that entry. FP64 has 53 significant bits, so 1 and the next larger number differ by $2^{-52}$, which serves as our reference level.
Where an input would trigger the guard, we bypassed it, so that the tests measure the algorithm itself.

\paragraph{Real products.}
At $s = 16$, products with $\phi \le 2$ are more accurate than those of oneMKL in both measures (Figure~\ref{fig:accuracy}), with only $0.06$--$0.07\times$ its Frobenius error.
The reason is that oneMKL rounds repeatedly while it sums $K = 16\text{k}$ products, whereas Ozaki-II sums exact integers and rounds only once.
For uniform inputs, every entry equals the correctly rounded quadruple-precision result.
Fewer moduli cost accuracy: at $s = 14$, the Frobenius error for $\phi \le 2$ rises to $8$--$14\times$ that of oneMKL, so the points with $s < 16$ in Figure~\ref{fig:blas}(b) serve only as reference.

The integer arithmetic in our implementation is exact as well, including the three-instruction reduction (Section~\ref{sec:coexec}).
Reducing after every slab along $K$ gives bit-for-bit the same result as reducing once after the full sum. For uniform inputs at $s = 16$, all 64 entries sampled at each of $K = 1024$ and $4096$ also equal the exact rational result, correctly rounded.

\paragraph{Wide exponent ranges.}
When entries differ too much in size, $s = 16$ is no longer enough.
At $\phi = 4$, the Frobenius error is still about half that of oneMKL, but the worst entry has an error of $1.1 \times 10^{-11}$, against $3.4 \times 10^{-15}$ for oneMKL.
Raising $s$ to 20 brings it down to $2.0 \times 10^{-16}$, below $2^{-52}$.
By default, the guard sends such inputs to AVX-512 FP64 to avoid these errors. Section~\ref{sec:limits} discusses the choice between the two remedies.

\paragraph{Complex products.}
Complex 2M products use their own table of moduli, so we test them separately, drawing the real and imaginary parts independently from the distributions above.
For $\phi \le 2$, they are again more accurate than oneMKL \texttt{zgemm} in both measures, with $0.07$--$0.11\times$ its Frobenius error at $s = 17$ and $0.06$--$0.07\times$ at $s = 18$.
At $\phi = 4$, the Frobenius error remains smaller at $s = 18$ ($0.12\times$) but not at $s = 17$ ($1.17\times$), and the worst entries, with errors of $1.8 \times 10^{-13}$ and $1.4 \times 10^{-12}$, are both less accurate than the $3.0 \times 10^{-15}$ of oneMKL.

\subsection{Throughput and Workspace Memory}
\label{sec:dgemm_eval}

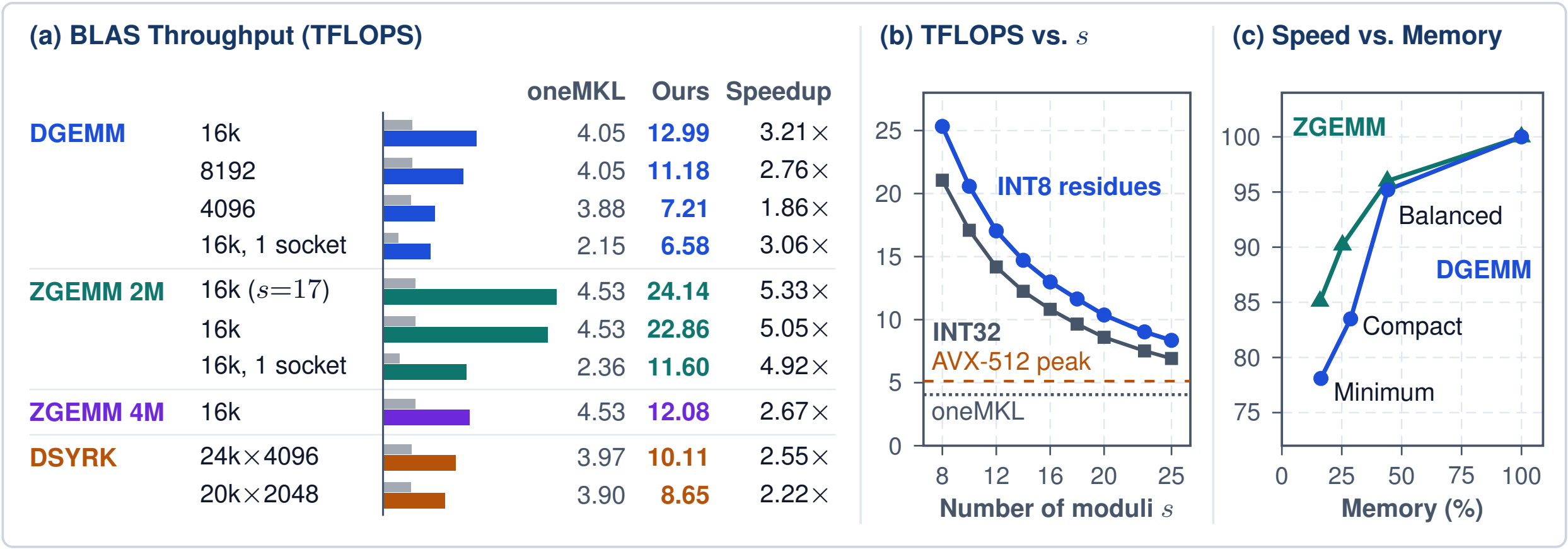
\begin{figure}[!t]
\centering
\definecolor{cobalt}{HTML}{1D4ED8}
\definecolor{violet}{HTML}{6D28D9}
\begin{tikzpicture}[x=1mm,y=1mm,font=\sffamily\fontsize{8.3}{9.6}\selectfont,text=ink]
  \pgfplotsset{panel/.style={
    scale only axis, height=37mm, width=28mm, axis lines=box,
    axis line style={slate, line width=0.7pt}, tick style={slate, line width=0.5pt},
    tick align=outside, tick pos=left, major tick length=1mm,
    grid=major, major grid style={gridcol, densely dashed, line width=0.45pt},
    label style={text=slate, font=\sffamily\fontsize{8.3}{9.6}\selectfont\bfseries},
    tick label style={text=slate, font=\sffamily\fontsize{8}{9.2}\selectfont}, xlabel shift=-1mm, clip=false}}
  \tikzset{b/.style={inner sep=1pt, font=\sffamily\fontsize{8.3}{9.6}\selectfont\bfseries}, r/.style={inner sep=1pt}, h/.style={anchor=west,font=\sffamily\fontsize{8.7}{10}\selectfont\bfseries,text=navy}}
  \fill[white,rounded corners=3pt] (0,0) rectangle (164,57); \draw[rulecol,rounded corners=3pt,line width=0.7pt] (0,0) rectangle (164,57);
  \draw[gridcol,line width=0.65pt] (90,2.4) -- (90,54.6); \draw[gridcol,line width=0.65pt] (127,2.4) -- (127,54.6);
  \node[h] at (1.6,53.4) {(a) BLAS Throughput (TFLOPS)};
  \node[h] at (90.8,53.4) {(b) TFLOPS vs.\ $s$};
  \node[h] at (127.8,53.4) {(c) Speed vs.\ Memory};
  \node[b,anchor=base east,text=slate] at (65.8,46.9) {oneMKL};\node[b,anchor=base east,text=slate] at (74.6,46.9) {Ours};\node[b,anchor=base east,text=slate] at (87.4,46.9) {Speedup};
  \node[b,anchor=west,text=cobalt] at (2.4,43.40) {DGEMM};
  \node[r,anchor=west] at (20.3,43.40) {16k};
  \fill[slate!50] (39.9,43.70) rectangle (42.96,44.75); \fill[cobalt] (39.9,42.00) rectangle (49.71,43.60);
  \node[r,anchor=east,text=slate] at (65.8,43.40) {4.05};\node[b,anchor=east,text=cobalt] at (74.6,43.40) {12.99};\node[r,anchor=east] at (87.4,43.40) {3.21$\times$};
  \node[r,anchor=west] at (20.3,39.45) {8192};
  \fill[slate!50] (39.9,39.75) rectangle (42.96,40.80); \fill[cobalt] (39.9,38.05) rectangle (48.34,39.65);
  \node[r,anchor=east,text=slate] at (65.8,39.45) {4.05};\node[b,anchor=east,text=cobalt] at (74.6,39.45) {11.18};\node[r,anchor=east] at (87.4,39.45) {2.76$\times$};
  \node[r,anchor=west] at (20.3,35.50) {4096};
  \fill[slate!50] (39.9,35.80) rectangle (42.83,36.85); \fill[cobalt] (39.9,34.10) rectangle (45.34,35.70);
  \node[r,anchor=east,text=slate] at (65.8,35.50) {3.88};\node[b,anchor=east,text=cobalt] at (74.6,35.50) {7.21};\node[r,anchor=east] at (87.4,35.50) {1.86$\times$};
  \node[r,anchor=west] at (20.3,31.55) {16k, 1 socket};
  \fill[slate!50] (39.9,31.85) rectangle (41.52,32.90); \fill[cobalt] (39.9,30.15) rectangle (44.87,31.75);
  \node[r,anchor=east,text=slate] at (65.8,31.55) {2.15};\node[b,anchor=east,text=cobalt] at (74.6,31.55) {6.58};\node[r,anchor=east] at (87.4,31.55) {3.06$\times$};
  \draw[gridcol,line width=0.45pt] (2.8,29.15) -- (87.4,29.15);
  \node[b,anchor=west,text=teal] at (2.4,26.80) {ZGEMM 2M};
  \node[r,anchor=west] at (20.3,26.80) {16k ($s{=}17$)};
  \fill[slate!50] (39.9,27.10) rectangle (43.32,28.15); \fill[teal] (39.9,25.40) rectangle (58.13,27.00);
  \node[r,anchor=east,text=slate] at (65.8,26.80) {4.53};\node[b,anchor=east,text=teal] at (74.6,26.80) {24.14};\node[r,anchor=east] at (87.4,26.80) {5.33$\times$};
  \node[r,anchor=west] at (20.3,22.85) {16k};
  \fill[slate!50] (39.9,23.15) rectangle (43.32,24.20); \fill[teal] (39.9,21.45) rectangle (57.16,23.05);
  \node[r,anchor=east,text=slate] at (65.8,22.85) {4.53};\node[b,anchor=east,text=teal] at (74.6,22.85) {22.86};\node[r,anchor=east] at (87.4,22.85) {5.05$\times$};
  \node[r,anchor=west] at (20.3,18.90) {16k, 1 socket};
  \fill[slate!50] (39.9,19.20) rectangle (41.68,20.25); \fill[teal] (39.9,17.50) rectangle (48.66,19.10);
  \node[r,anchor=east,text=slate] at (65.8,18.90) {2.36};\node[b,anchor=east,text=teal] at (74.6,18.90) {11.60};\node[r,anchor=east] at (87.4,18.90) {4.92$\times$};
  \draw[gridcol,line width=0.45pt] (2.8,16.50) -- (87.4,16.50);
  \node[b,anchor=west,text=violet] at (2.4,14.15) {ZGEMM 4M};
  \node[r,anchor=west] at (20.3,14.15) {16k};
  \fill[slate!50] (39.9,14.45) rectangle (43.32,15.50); \fill[violet] (39.9,12.75) rectangle (49.02,14.35);
  \node[r,anchor=east,text=slate] at (65.8,14.15) {4.53};\node[b,anchor=east,text=violet] at (74.6,14.15) {12.08};\node[r,anchor=east] at (87.4,14.15) {2.67$\times$};
  \draw[gridcol,line width=0.45pt] (2.8,11.75) -- (87.4,11.75);
  \node[b,anchor=west,text=amberdk] at (2.4,9.40) {DSYRK};
  \node[r,anchor=west] at (20.3,9.40) {24k${\times}$4096};
  \fill[slate!50] (39.9,9.70) rectangle (42.90,10.75); \fill[amberdk] (39.9,8.00) rectangle (47.53,9.60);
  \node[r,anchor=east,text=slate] at (65.8,9.40) {3.97};\node[b,anchor=east,text=amberdk] at (74.6,9.40) {10.11};\node[r,anchor=east] at (87.4,9.40) {2.55$\times$};
  \node[r,anchor=west] at (20.3,5.45) {20k${\times}$2048};
  \fill[slate!50] (39.9,5.75) rectangle (42.84,6.80); \fill[amberdk] (39.9,4.05) rectangle (46.43,5.65);
  \node[r,anchor=east,text=slate] at (65.8,5.45) {3.90};\node[b,anchor=east,text=amberdk] at (74.6,5.45) {8.65};\node[r,anchor=east] at (87.4,5.45) {2.22$\times$};
  \draw[slate,line width=0.6pt] (39.9,3.25) -- (39.9,45.6);

  \begin{axis}[panel, at={(96.6mm,10.6mm)}, anchor=south west, xlabel={Number of moduli $s$},
    xmin=6.6, xmax=26.4, ymin=0, ymax=28, xtick={8,12,16,20,25}, xticklabels={8,12,16,20,25}, ytick={0,5,10,15,20,25}, yticklabels={0,5,10,15,20,25}]
    \draw[amberdk, dashed, line width=0.8pt] (axis cs:6.6,5.12) -- (axis cs:26.4,5.12);
    \draw[slate, densely dotted, line width=0.9pt] (axis cs:6.6,4.05) -- (axis cs:26.4,4.05);
    \addplot[color=slate, line width=1.1pt, mark=square*, mark size=1.4pt] coordinates
      {(8,21.06)(10,17.09)(12,14.18)(14,12.25)(16,10.82)(18,9.65)(20,8.60)(23,7.52)(25,6.92)};
    \addplot[color=cobalt, line width=1.3pt, mark=*, mark size=1.6pt] coordinates
      {(8,25.33)(10,20.58)(12,17.04)(14,14.71)(16,12.99)(18,11.64)(20,10.37)(23,9.03)(25,8.36)};
    \node[b, anchor=west, text=cobalt] at (axis cs:11.8,20.6) {INT8 residues};
    \node[b, anchor=west, text=slate] at (axis cs:7.0,9.0) {INT32};
    \node[r, anchor=south west, text=amberdk] at (axis cs:6.9,5.3) {AVX-512 peak};
    \node[r, anchor=north west, text=slate] at (axis cs:6.9,3.8) {oneMKL};
  \end{axis}

  \begin{axis}[panel, at={(134.2mm,10.6mm)}, anchor=south west, width=27.4mm, xlabel={Memory (\%)},
    xmin=0, xmax=109, ymin=72, ymax=104, xtick={0,25,50,75,100}, xticklabels={0,25,50,75,100}, ytick={75,80,85,90,95,100}, yticklabels={75,80,85,90,95,100}]
    \addplot[color=teal, line width=1.3pt, mark=triangle*, mark size=2pt] coordinates {(15.9,85.1)(25.3,90.2)(44.0,96.0)(100,100)};
    \addplot[color=cobalt, line width=1.3pt, mark=*, mark size=1.6pt] coordinates {(16.3,78.1)(28.7,83.5)(44.2,95.2)(100,100)};
    \node[r, anchor=west] at (axis cs:20,76.9) {Minimum};
    \node[r, anchor=west] at (axis cs:32,82.7) {Compact};
    \node[r, anchor=west] at (axis cs:47,92.9) {Balanced};
    \node[b, anchor=west, text=teal] at (axis cs:3,100.9) {ZGEMM};
    \node[b, anchor=east, text=cobalt] at (axis cs:106,88.0) {DGEMM};
  \end{axis}
\end{tikzpicture}
\caption{BLAS throughput on 64 cores.
(a) Our library against oneMKL~2025.3 (gray bars) in the same job, with $s = 16$ for real and $s = 18$ for complex products unless noted; one socket has 32 cores, and \texttt{DSYRK} updates the lower triangle with $\alpha = -1$, $\beta = 1$.
(b) At order 16k, throughput falls as $1/s$ under both designs ($R^2 \ge 0.9997$ over nine values of $s$), and INT8 residues stay 20--21\% ahead of the INT32 design. The AVX-512 peak is the theoretical value at the base clock.
(c) Throughput and workspace memory of the four presets (Table~\ref{tab:presets}) at order 16k, in percent of the uncapped Performance preset (16.1~GiB real, 36.1~GiB complex 2M); the vertical axis starts at 72\%. This sweep has its own Performance runs, so they differ slightly from~(a).}
\label{fig:blas}
\end{figure}

\paragraph{Real and complex BLAS.}
On 64 cores at order 16k, real DGEMM reaches 12.99~TFLOPS at $s = 16$. This is $3.21\times$ oneMKL and about $2.5\times$ the theoretical AVX-512 peak at the base clock (5.12~TFLOPS; Figure~\ref{fig:blas}(a)).
2M complex ZGEMM~\cite{caday2026twom} reaches $5.05\times$ oneMKL at $s = 18$. Using 17 moduli raises this to $5.33\times$, but increases the error on inputs with a wide exponent range (Section~\ref{sec:accuracy}).
4M can handle real and imaginary parts of very different magnitude (Section~\ref{sec:extensions}). Selected on the same test inputs, it reaches $2.67\times$ oneMKL at $s = 18$.
Lower-triangular \texttt{DSYRK} encodes $A$ only once and skips the micro-tiles of the upper triangle, which gives $2.22$--$2.55\times$ oneMKL on large trailing-update shapes.
Going from one socket to two makes real products at order 16k $1.98\times$ as fast.

\paragraph{Number of moduli.}
We tested nine values of $s$ from 8 to 25. Throughput falls roughly as $1/s$ in both designs (Figure~\ref{fig:blas}(b)), while INT8 residues stay 20--21\% ahead of the INT32 design.
Even at $s = 25$, which provides 190 signed bits, throughput is 8.36~TFLOPS, still $2.06\times$ oneMKL and above the theoretical AVX-512 peak at the base clock.

\begin{figure}[!t]
\centering
\definecolor{cobalt}{HTML}{1D4ED8}
\begin{tikzpicture}[x=1mm,y=1mm,font=\sffamily\fontsize{8.5}{9.6}\selectfont,text=ink]
  \node[inner sep=0pt, anchor=west, text=navy, font=\sffamily\fontsize{8.7}{10}\selectfont\bfseries] at (0.00,46.30) {(a) Square products (TFLOPS)};
  \begin{axis}[at={(6.5mm,6.6mm)}, anchor=south west, scale only axis, width=61mm, height=36.2mm,
    xmin=2.8, xmax=25.6, ymin=0, ymax=14.6, xtick={4.096,8.192,12.288,16.384,20.48,24.576}, xticklabels={4096,8192,12k,16k,20k,24k}, ytick={0,2,4,6,8,10,12,14}, yticklabels={0,2,4,6,8,10,12,14},
    xlabel={Matrix order}, xlabel style={text=slate, yshift=3pt, font=\sffamily\fontsize{8.7}{10}\selectfont\bfseries},
    tick label style={font=\sffamily\fontsize{8.5}{9.6}\selectfont}, axis lines*=box, tick pos=left, tick align=outside, major tick length=1mm, axis line style={slate, line width=0.7pt}, tick style={slate, line width=0.5pt},
    grid=major, major grid style={gridcol, line width=0.45pt}, clip=false]
    \draw[amberdk, dashed, line width=0.85pt] (axis cs:2.8,5.12) -- (axis cs:25.6,5.12);
    \addplot[slate, only marks, mark=triangle*, mark size=1.9pt] coordinates {(4.096,3.88)(8.192,4.05)(16.384,4.05)};
    \addplot[slate, line width=1.15pt, mark=square*, mark size=1.5pt] coordinates {(4.096,6.69)(7.040,6.93)(8.192,9.03)(10.240,6.98)(11.520,9.20)(12.288,10.14)(16.384,10.82)(20.480,8.95)(24.576,8.85)};
    \addplot[cobalt, line width=1.35pt, mark=*, mark size=1.7pt] coordinates {(4.096,7.21)(7.040,10.10)(8.192,11.18)(10.240,10.59)(11.520,10.93)(12.288,11.55)(16.384,12.99)(20.480,11.29)(24.576,12.29)};
    \node[anchor=south west, inner sep=1pt, text=cobalt, font=\sffamily\fontsize{8.5}{9.6}\selectfont\bfseries] at (axis cs:17.2,12.75) {INT8 residues};
    \node[anchor=south west, inner sep=1pt, text=slate, font=\sffamily\fontsize{8.5}{9.6}\selectfont\bfseries] at (axis cs:12.6,8.0) {INT32 design};
    \node[anchor=south east, inner sep=1pt, text=amberdk] at (axis cs:25.3,5.25) {AVX-512 peak};
    \node[anchor=north east, inner sep=1.5pt, text=slate] at (axis cs:25.3,3.95) {oneMKL};
  \end{axis}
  \node[inner sep=0pt, anchor=west, text=navy, font=\sffamily\fontsize{8.7}{10}\selectfont\bfseries] at (75.50,46.30) {(b) Other shapes and layouts (TFLOPS)};
  \draw[gridcol, line width=0.45pt] (115.39,6.90) -- (115.39,43.00);
  \node[inner sep=0pt, anchor=center, text=ink] at (115.39,5.00) {6};
  \draw[gridcol, line width=0.45pt] (124.17,6.90) -- (124.17,43.00);
  \node[inner sep=0pt, anchor=center, text=ink] at (124.17,5.00) {8};
  \draw[gridcol, line width=0.45pt] (132.94,6.90) -- (132.94,43.00);
  \node[inner sep=0pt, anchor=center, text=ink] at (132.94,5.00) {10};
  \draw[gridcol, line width=0.45pt] (141.72,6.90) -- (141.72,43.00);
  \node[inner sep=0pt, anchor=center, text=ink] at (141.72,5.00) {12};
  \draw[gridcol, line width=0.45pt] (150.50,6.90) -- (150.50,43.00);
  \node[inner sep=0pt, anchor=center, text=ink] at (150.50,5.00) {14};
  \draw[amberdk, dashed, line width=0.85pt] (111.53,6.90) -- (111.53,43.00);
  \node[inner sep=0pt, anchor=east, text=slate, font=\sffamily\fontsize{8.7}{10}\selectfont\bfseries] at (165.00,41.60) {gain};
  \node[inner sep=0pt, anchor=west, text=slate, font=\sffamily\fontsize{8.7}{10}\selectfont\bfseries] at (75.50,41.60) {$M \times N \times K$};
  \node[inner sep=0pt, anchor=west, text=ink] at (77.00,38.32) {32k\,$\times$\,4096\,$\times$\,16k};
  \draw[cobalt!45, line width=1.7pt] (122.02,38.32) -- (134.13,38.32);
  \fill[slate] (121.27,37.57) rectangle (122.77,39.07);
  \fill[cobalt] (134.13,38.32) circle (0.9);
  \node[inner sep=0pt, anchor=west, text=cobalt, font=\sffamily\fontsize{8.7}{10}\selectfont\bfseries] at (135.83,38.32) {10.27};
  \node[inner sep=0pt, anchor=east, text=ink] at (165.00,38.32) {37\%};
  \node[inner sep=0pt, anchor=west, text=ink] at (77.00,35.04) {32k\,$\times$\,4096\,$\times$\,8192};
  \draw[cobalt!45, line width=1.7pt] (123.03,35.04) -- (131.76,35.04);
  \fill[slate] (122.28,34.29) rectangle (123.78,35.79);
  \fill[cobalt] (131.76,35.04) circle (0.9);
  \node[inner sep=0pt, anchor=west, text=cobalt, font=\sffamily\fontsize{8.7}{10}\selectfont\bfseries] at (133.46,35.04) {9.73};
  \node[inner sep=0pt, anchor=east, text=ink] at (165.00,35.04) {26\%};
  \node[inner sep=0pt, anchor=west, text=ink] at (77.00,31.76) {4096\,$\times$\,32k\,$\times$\,16k};
  \draw[cobalt!45, line width=1.7pt] (125.40,31.76) -- (130.18,31.76);
  \fill[slate] (124.65,31.01) rectangle (126.15,32.51);
  \fill[cobalt] (130.18,31.76) circle (0.9);
  \node[inner sep=0pt, anchor=west, text=cobalt, font=\sffamily\fontsize{8.7}{10}\selectfont\bfseries] at (131.88,31.76) {9.37};
  \node[inner sep=0pt, anchor=east, text=ink] at (165.00,31.76) {13\%};
  \node[inner sep=0pt, anchor=west, text=ink] at (77.00,28.48) {16k\,$\times$\,16k\,$\times$\,4096};
  \draw[cobalt!45, line width=1.7pt] (133.30,28.48) -- (138.04,28.48);
  \fill[slate] (132.55,27.73) rectangle (134.05,29.23);
  \fill[cobalt] (138.04,28.48) circle (0.9);
  \node[inner sep=0pt, anchor=west, text=cobalt, font=\sffamily\fontsize{8.7}{10}\selectfont\bfseries] at (139.74,28.48) {11.16};
  \node[inner sep=0pt, anchor=east, text=ink] at (165.00,28.48) {11\%};
  \node[inner sep=0pt, anchor=west, text=ink] at (77.00,25.20) {8192\,$\times$\,32k\,$\times$\,8192};
  \draw[cobalt!45, line width=1.7pt] (129.92,25.20) -- (131.58,25.20);
  \fill[slate] (129.17,24.45) rectangle (130.67,25.95);
  \fill[cobalt] (131.58,25.20) circle (0.9);
  \node[inner sep=0pt, anchor=west, text=cobalt, font=\sffamily\fontsize{8.7}{10}\selectfont\bfseries] at (133.28,25.20) {9.69};
  \node[inner sep=0pt, anchor=east, text=ink] at (165.00,25.20) {4\%};
  \node[inner sep=0pt, anchor=west, text=slate, font=\sffamily\fontsize{8.7}{10}\selectfont\bfseries] at (75.50,21.92) {Square, order 16k};
  \node[inner sep=0pt, anchor=west, text=ink] at (77.00,18.64) {update, $C \leftarrow C - AB$};
  \draw[cobalt!45, line width=1.7pt] (136.46,18.64) -- (145.89,18.64);
  \fill[slate] (135.71,17.89) rectangle (137.21,19.39);
  \fill[cobalt] (145.89,18.64) circle (0.9);
  \node[inner sep=0pt, anchor=west, text=cobalt, font=\sffamily\fontsize{8.7}{10}\selectfont\bfseries] at (147.59,18.64) {12.95};
  \node[inner sep=0pt, anchor=east, text=ink] at (165.00,18.64) {20\%};
  \node[inner sep=0pt, anchor=west, text=ink] at (77.00,15.36) {$A$ transposed};
  \draw[cobalt!45, line width=1.7pt] (135.53,15.36) -- (144.31,15.36);
  \fill[slate] (134.78,14.61) rectangle (136.28,16.11);
  \fill[cobalt] (144.31,15.36) circle (0.9);
  \node[inner sep=0pt, anchor=west, text=cobalt, font=\sffamily\fontsize{8.7}{10}\selectfont\bfseries] at (146.01,15.36) {12.59};
  \node[inner sep=0pt, anchor=east, text=ink] at (165.00,15.36) {19\%};
  \node[inner sep=0pt, anchor=west, text=ink] at (77.00,12.08) {$B$ transposed};
  \draw[cobalt!45, line width=1.7pt] (134.83,12.08) -- (143.21,12.08);
  \fill[slate] (134.08,11.33) rectangle (135.58,12.83);
  \fill[cobalt] (143.21,12.08) circle (0.9);
  \node[inner sep=0pt, anchor=west, text=cobalt, font=\sffamily\fontsize{8.7}{10}\selectfont\bfseries] at (144.91,12.08) {12.34};
  \node[inner sep=0pt, anchor=east, text=ink] at (165.00,12.08) {18\%};
  \node[inner sep=0pt, anchor=west, text=ink] at (77.00,8.80) {both transposed};
  \draw[cobalt!45, line width=1.7pt] (133.56,8.80) -- (141.46,8.80);
  \fill[slate] (132.81,8.05) rectangle (134.31,9.55);
  \fill[cobalt] (141.46,8.80) circle (0.9);
  \node[inner sep=0pt, anchor=west, text=cobalt, font=\sffamily\fontsize{8.7}{10}\selectfont\bfseries] at (143.16,8.80) {11.94};
  \node[inner sep=0pt, anchor=east, text=ink] at (165.00,8.80) {18\%};
\end{tikzpicture}
\caption{Other sizes, shapes, and layouts ($s = 16$, 64 cores).
(a)~Square products from order 4096 to 24k, against the INT32 design and oneMKL.
(b)~Rectangular products, and order-16k products with transposed operands or a Schur-complement update; each row runs from the INT32 design (square) to INT8 residues (circle).
Dashed lines mark the theoretical AVX-512 peak at the base clock. Orders 4096, 8192, 16k, and 24k in~(a) are medians of three rounds; every other point is one window of at least 6\,s.}
\label{fig:generality}
\end{figure}
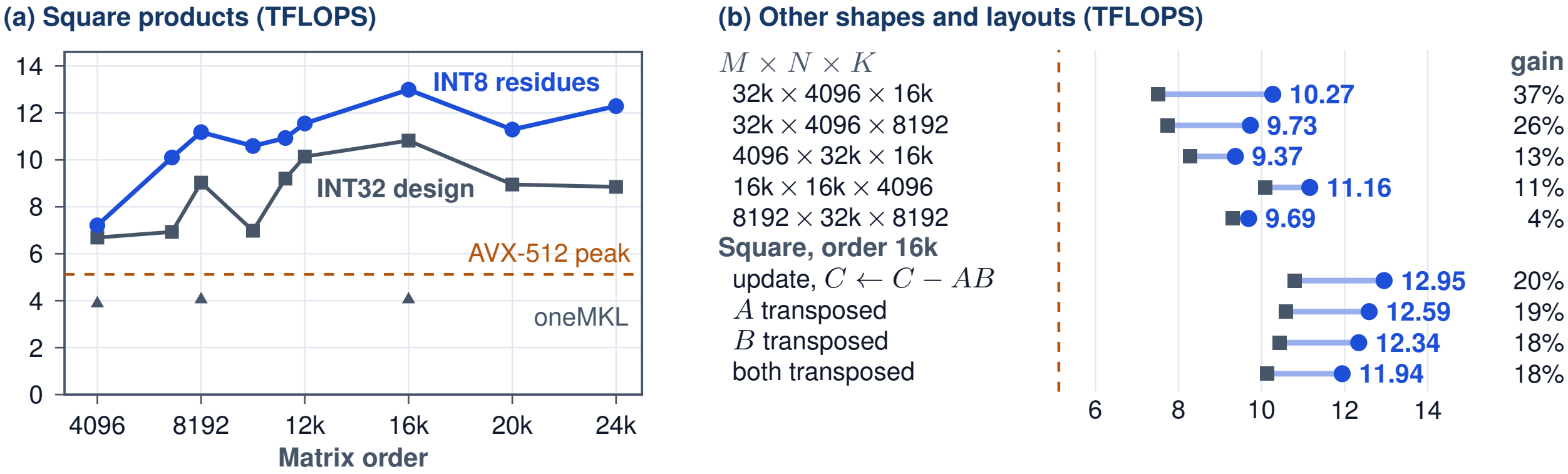

\paragraph{Generality.}
The blocking analysis so far used square products at order 16k as its example. Figure~\ref{fig:generality} applies the same blocking rules to 18 combinations of size, shape, and layout, without retuning for any of them.
INT8 residues are faster than the INT32 design in every case, by 4--52\%, and throughput always exceeds the theoretical AVX-512 peak at the base clock.
The largest gain comes at order 10240, where the INT32 design drops to 6.98~TFLOPS while INT8 residues sustain 10.59~TFLOPS. The smallest, 4\%, comes from the 8192~$\times$~32k~$\times$~8192 rectangle. All three transposed layouts and the Schur-complement update gain 18--20\%.

Against oneMKL, the crossover on 64 cores sits near order 2560: throughput is $0.87\times$ oneMKL at order 2048 (median of three rounds) and about equal to it at 2560 (one window).
The lead grows with the matrix, to $1.86\times$, $2.76\times$, and $3.21\times$ at orders 4096, 8192, and 16k.
At order 24k, where a product is first divided into outer blocks (Section~\ref{sec:cache}), real products still reach 12.29~TFLOPS and 2M complex products 21.84~TFLOPS.

\paragraph{First calls.}
Each socket initializes its local workspace in parallel, in line with non-uniform memory access (NUMA).
Including initialization, the first call of real DGEMM at order 16k takes only 0.76\,s, against 0.68\,s for a warm call.
With initialization counted for both libraries, the first call is $2.77\times$ as fast as with oneMKL.

\paragraph{Workspace memory.}
Halving the workspace costs little. At order 16k, the Balanced preset divides the output into outer blocks and more than halves the workspace, yet real and 2M complex products keep 95\% and 96\% of their uncapped speed (Figure~\ref{fig:blas}(c)): the former reach 12.39~TFLOPS in 7.13~GiB, the latter 21.96~TFLOPS in 15.88~GiB.

Only tighter caps have a clear price. The Compact and Minimum presets save up to 84\% of the workspace, while real products keep 78--84\% of their speed and complex ones 85--90\%.
Outer blocks alone are then often not enough. The library also divides $K$ into outer chunks, so the residues of $C$ must be written back and read in again between chunks, and more encoding is needed (Section~\ref{sec:extensions}).
Even with the workspace capped at 3~GiB, real products sustain 10.65 and 10.43~TFLOPS at orders 24k and 32k (one window each).

\subsection{Performance Analysis}
\label{sec:ablation}

\begin{table}[!htbp]
\centering
\small
\setlength{\tabcolsep}{4.2pt}
\caption{The fused loop and INT8 residues, each turned on and off (64 cores, order 16k, medians of three rounds). ``Reductions'' counts how often each element of $C$ is reduced. All versions use $k_c = 1024$ and core blocks that fit in L2, 22 rows of micro-tiles for INT32 and 86 for INT8. When reduction is separate, INT8 versions buffer up to 64 finished micro-tiles per core and then reduce them, while INT32 versions reduce after the last slab. Speedups are relative to the first row; like the percentages in the text, they are medians of ratios taken within each round.}
\label{tab:fusion}
\begin{tabular}{@{}lclrrrrrr@{}}
\toprule
& & & \multicolumn{3}{c}{DGEMM, $s = 16$} & \multicolumn{3}{c}{ZGEMM 2M, $s = 18$} \\
\cmidrule(lr){4-6} \cmidrule(l){7-9}
Partial sums & Reductions & Carried out & Time (ms) & Clock (GHz) & Speedup & Time (ms) & Clock (GHz) & Speedup \\
\midrule
INT32 & 1 & separate & 868.4 & 2.411 & $1.00\times$ & 1873.7 & 2.333 & $1.00\times$ \\
INT32 & 1 & fused & 845.6 & 2.382 & $1.03\times$ & 1854.7 & 2.321 & $1.01\times$ \\
INT8 & 16 & separate & 750.9 & 2.473 & $1.16\times$ & 1696.9 & 2.469 & $1.10\times$ \\
INT8 & 16 & fused & 679.8 & 2.277 & $1.28\times$ & 1538.4 & 2.274 & $1.22\times$ \\
\bottomrule
\end{tabular}
\end{table}

\paragraph{Fusion and INT8 residues.}
This section uses products at order 16k on 64 cores, unless noted otherwise, to show where the speed comes from.
The more often $C$ is reduced, the more it matters that the reduction is fused into the AMX loop. Table~\ref{tab:fusion} fixes the slab length at 1024 and turns the fused loop and INT8 residues on and off.
With INT32 partial sums, every element of $C$ is reduced only once, and moving the reduction out of the loop makes real products just 2.7\% slower and complex ones 1.0\%.
With INT8 residues, every element is reduced 16 times, and the same change costs 11.2\% and 9.8\%. The matrix unit then idles more and the clock rises, so the loss in cycles is larger still, 20.5\% and 19.4\%.
These differences include the cost of staging the data, because a separate pass must first buffer the finished micro-tiles.
The INT32 versions in the table also use slabs of 1024. In the comparisons of the complete designs below, the INT32 design uses its own best slab length, 640.

\begin{figure}[!t]
\centering
\definecolor{cobalt}{HTML}{1D4ED8}
\begin{tikzpicture}[x=1mm,y=1mm,font=\sffamily\fontsize{8.5}{9.8}\selectfont,text=ink]
  \pgfplotsset{panel/.style={
    scale only axis, width=68mm, height=40mm, axis lines=box,
    axis line style={slate, line width=0.7pt}, tick style={slate, line width=0.5pt},
    tick align=outside, tick pos=left, major tick length=1mm,
    ymajorgrids=true, major grid style={gridcol, densely dashed, line width=0.45pt},
    label style={text=slate, font=\sffamily\fontsize{8.7}{10}\selectfont\bfseries},
    tick label style={text=slate, font=\sffamily\fontsize{8.5}{9.8}\selectfont},
    ymin=8.2, ymax=14.6, ytick={9,10,11,12,13,14}, yticklabels={9,10,11,12,13,14},
    ylabel={TFLOPS}, ylabel shift=-1mm, xlabel shift=-0.6mm}}
  \tikzset{v/.style={inner sep=0.5pt, font=\sffamily\fontsize{8.5}{9.6}\selectfont\bfseries},
    two/.style={inner sep=0.5pt, fill=white, align=center, font=\sffamily\fontsize{8.5}{9.6}\selectfont}}
  \node[anchor=west,inner sep=0pt,font=\sffamily\fontsize{8.7}{10}\selectfont\bfseries,text=navy] at (0,55.2) {(a) Slab length};
  \node[anchor=west,inner sep=0pt,font=\sffamily\fontsize{8.7}{10}\selectfont\bfseries,text=navy] at (84.5,55.2) {(b) Core-block height};

  \begin{axis}[panel, at={(10mm,11mm)}, anchor=south west, xmin=440, xmax=1608,
    xtick={512,768,1024,1280,1536}, xticklabels={512,768,1024,1280,1536}, xlabel={Slab length $k_c$}]
    \fill[cobalt, fill opacity=0.09] (axis cs:976,8.2) rectangle (axis cs:1072,14.6);
    \addplot[slate, line width=1.2pt, densely dashed, mark=square*, mark size=1.9pt, mark options={solid, fill=white, line width=0.9pt}] coordinates
      {(512,10.72)(640,10.85)(768,10.79)(896,10.61)(1024,10.45)(1280,10.09)(1408,9.35)(1536,9.12)};
    \addplot[cobalt, line width=1.4pt, mark=*, mark size=2.1pt, mark options={solid, fill=white, line width=0.95pt}] coordinates
      {(512,10.02)(640,10.62)(768,10.89)(896,11.29)(1024,11.53)};
    \node[v, anchor=south, text=cobalt] at (axis cs:1024,11.86) {11.53};
    \node[v, anchor=south, text=slate] at (axis cs:640,11.16) {10.85};
    \node[v, anchor=north, text=slate] at (axis cs:1024,10.12) {10.45};
    \node[v, anchor=south east, text=cobalt] at (axis cs:930,11.86) {INT8 residues};
    \node[v, anchor=south west, text=slate] at (axis cs:1190,10.52) {INT32 design};
    \draw[slate, line width=0.7pt] (rel axis cs:0,0) rectangle (rel axis cs:1,1);
  \end{axis}

  \begin{axis}[panel, at={(94.5mm,11mm)}, anchor=south west, xmin=0.5, xmax=5.5,
    xtick={1,2,3,4,5}, xticklabels={512,1024,2048,2048,2752}, xlabel={Core-block height $m_c$}]
    \fill[cobalt, fill opacity=0.09] (axis cs:4.6,8.2) rectangle (axis cs:5.4,14.6);
    \draw[slate!70, line width=0.55pt] (axis cs:3.5,8.2) -- (axis cs:3.5,14.6);
    \node[inner sep=0pt, anchor=base, text=slate] at (axis cs:2,8.5) {16 cores/strip};
    \node[inner sep=0pt, anchor=base, text=slate] at (axis cs:4.5,8.5) {32 cores/strip};
    \addplot[slate, line width=1.2pt, densely dashed, mark=square*, mark size=1.9pt, mark options={solid, fill=white, line width=0.9pt}] coordinates {(1,10.45)(2,9.81)};
    \addplot[crimsondk, only marks, mark=square*, mark size=1.9pt, mark options={solid, fill=white, line width=1pt}] coordinates {(2,9.81)};
    \addplot[cobalt, line width=1.4pt] coordinates {(1,11.53)(2,12.21)(3,12.70)(4,12.79)(5,12.98)};
    \addplot[cobalt, only marks, mark=*, mark size=2.1pt, mark options={solid, fill=white, line width=0.95pt}] coordinates {(1,11.53)(2,12.21)};
    \addplot[cobalt, only marks, mark=*, mark size=2.1pt] coordinates {(3,12.70)(4,12.79)(5,12.98)};
    \node[two, anchor=south] at (axis cs:1,11.86) {\textcolor{cobalt}{\bfseries 11.53}\\\textcolor{slate}{102\,GB}};
    \node[two, anchor=south] at (axis cs:2,12.54) {\textcolor{cobalt}{\bfseries 12.21}\\\textcolor{slate}{64\,GB}};
    \node[two, anchor=south] at (axis cs:3,13.03) {\textcolor{cobalt}{\bfseries 12.70}\\\textcolor{slate}{50\,GB}};
    \node[two, anchor=south] at (axis cs:4,13.12) {\textcolor{cobalt}{\bfseries 12.79}\\\textcolor{slate}{49\,GB}};
    \node[two, fill=none, anchor=south] at (axis cs:5,13.31) {\textcolor{cobalt}{\bfseries 12.98}\\\textcolor{slate}{44\,GB}};
    \node[two, anchor=north] at (axis cs:1,10.12) {\textcolor{slate}{\bfseries 10.45}\\\textcolor{slate}{95\,GB}};
    \node[two, anchor=west] at (axis cs:2.16,9.72) {\textcolor{crimsondk}{\bfseries 9.81}\\\textcolor{crimsondk}{130\,GB}};
    \node[v, anchor=north east, text=cobalt] at (axis cs:3.4,12.06) {INT8 residues};
    \node[v, anchor=south west, text=slate] at (axis cs:1.55,10.42) {INT32 design};
    \draw[slate, line width=0.7pt] (rel axis cs:0,0) rectangle (rel axis cs:1,1);
  \end{axis}
\end{tikzpicture}
\caption{One parameter changed at a time, order 16k, $s{=}16$, 64 cores.
(a)~Slab length, with a $512{\times}512$ core block; the INT8 loop runs up to $k_c{=}1024$.
(b)~Core-block height at $k_c{=}1024$ and $n_c{=}512$; labels give DRAM reads. Shaded bands mark the values we use at this order.
Hollow markers are short-window runs and solid markers are formal three-round medians; this sweep has its own runs, so its last point differs slightly from Figure~\ref{fig:blas}(a).}
\label{fig:mechanism}
\end{figure}
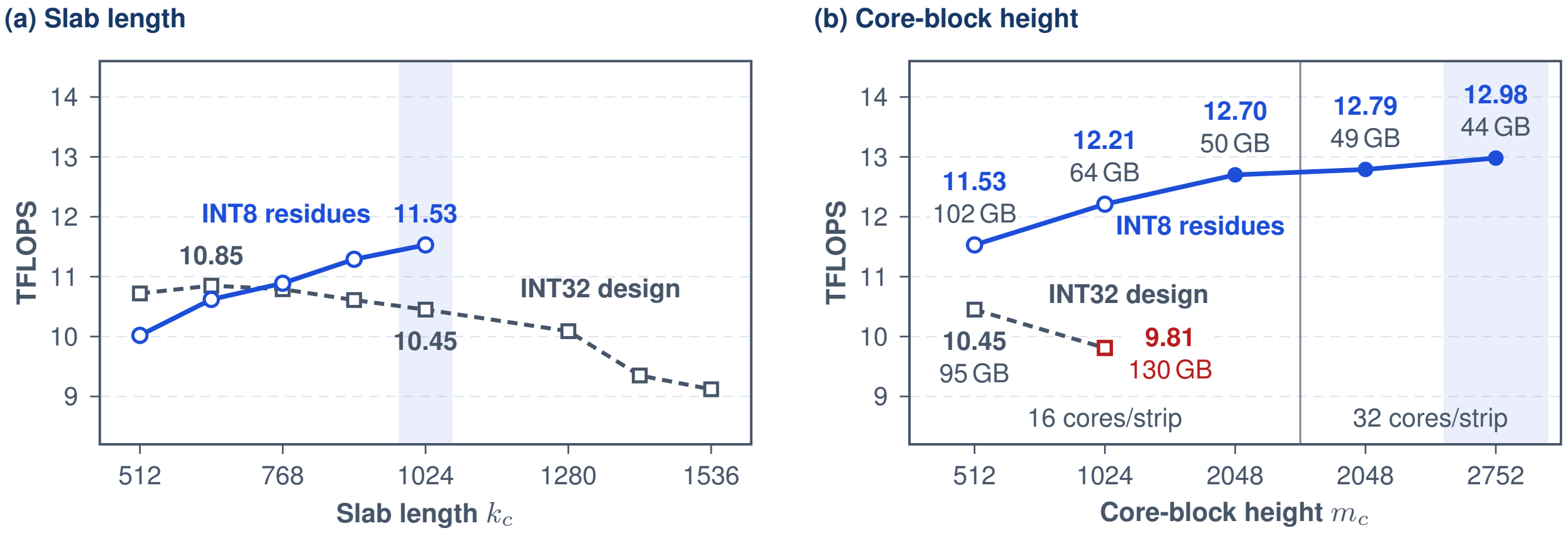

\paragraph{Block size.}
The main benefit of INT8 residues is that each core computes more rows with the same panel of $B$, so that $B$ is read fewer times (Section~\ref{sec:cache}).
Figure~\ref{fig:mechanism}(b) fixes the slab length at 1024 and only makes the core block taller. The two designs react in opposite ways.
When $m_c$ grows from 512 to 1024, the INT32 partial sums no longer fit in L2, DRAM reads rise instead of falling, and throughput drops from 10.45 to 9.81~TFLOPS. INT8 residues still fit, and throughput rises from 11.53 to 12.21~TFLOPS.
Raising $m_c$ further to 2048 gives 12.70~TFLOPS. Sharing one strip across all 32 cores of a socket adds another 0.7\%. Finally, $m_c = 2752$ gives 12.98~TFLOPS and cuts DRAM reads to 43.5~GB.
Without taller blocks, INT8 residues change little. Figure~\ref{fig:mechanism}(a) fixes the core block at $512 \times 512$ and varies only the slab length: at 1024, the length we use, INT8 residues are only about 6\% faster than the INT32 design at its best.
Their throughput rises with the slab length, because longer slabs mean fewer reductions. The INT32 design is fastest at 640 and 768 and slows down beyond that, because longer slabs crowd L1: at $k_c = 1280$, the micro-panel of $A$ alone takes 40 of its 48~KiB.
We also extended the exact range of the fast Barrett reduction to allow slabs of 1152 and 1280, but a separate three-round test showed no gain.

\paragraph{Cycles per step.}
Taller blocks also spread the cost of bringing in $B$ over more rows. We timed each row of micro-tiles on one core inside full calls, except in the last slab.
The first row of each slab reads $B$ from DRAM. With INT8 residues, this row is actually slower, at 462 cycles per step against 355 in the INT32 design. However, its cost is spread over up to 86 rows instead of 16, so it adds only 4.5 cycles to the average step, against 16.9 in the INT32 design.
The later rows also drop from 84.9 to 74.3 cycles per step. One important reason is that, for every micro-tile and slab, the INT32 design loads and stores 4~KiB of partial sums, four times as much as INT8 residues.
The later rows still miss the ideal of 64 cycles, partly because of L2 throughput: at full speed AMX takes in 64 bytes per cycle, while L2 sustains only about 50. Keeping $A$ in L1 relieves this pressure (Section~\ref{sec:cache}), but $B$ and $C$ still pass through L2.

\paragraph{DRAM reads.}
Taller blocks also mean fewer reads. The DRAM reads can be estimated as one pass of $A$, one pass of $B$ per strip, and the fixed reads of encoding and CRT. The INT32 design computes each strip in a left half and a right half, so it reads $A$ twice.
This predicts 88.0~GB per call for the INT32 design and 40.8~GB for INT8 residues. The volumes that we estimate from core-side counters are 81.2 and 44.8~GB, a reduction of about 45\%, and agree with the prediction to within 10\%.

\paragraph{Whole call.}
Finally, consider the whole call. INT8 residues reduce the core cycles per step by 21.5\%, from 115.6 to 90.7. This corresponds to 71\% of the AMX ceiling at the same clock.
At a fixed clock, this would be a speedup of $1.275\times$. Under the power cap of 250\,W per socket, however, the steady all-core clock also falls, from 2.413 to 2.278~GHz, probably because a busier matrix unit draws more power.
The two factors give $1.275 \times 0.944 \approx 1.20$, in line with the measured change from 812.9 to 676.9~ms.
On 1 and 8 cores, where the clock is not limited, the saved cycles turn fully into speed.

\paragraph{Hand-written loops.}
In a comparison that predates the INT8 loop, the INT32 loops written with C11 intrinsics under ICX~2025.3 reached only 81--92\% of the speed of hand-written assembly across six configurations, including 87\% at order 16k on 64 cores.

\FloatBarrier
\subsection{Linear Solvers}
\label{sec:solvers_eval}

\begin{table}[!htbp]
\centering
\small
\setlength{\tabcolsep}{4.5pt}
\caption{Dense LU and Cholesky linear solvers on 64 cores: medians of warm calls,
compared with oneMKL~2025.3 at the same order and in the same job.
The exponent-range guard keeps its default of 36 bits at order 16k and is relaxed to 48 bits at higher orders. No run falls back to AVX-512, and all attain
$R_{\mathrm{HPL}} \le$ $3.81\times 10^{-3}$. S3 WS is the workspace
that the matrix products need in Stage~3, without alignment padding, small auxiliary buffers,
and the copy of the matrix being factored.}
\label{tab:solvers}
\begin{tabular}{@{}lrrrrrrrrr@{}}
\toprule
& & & \multicolumn{4}{c}{Effective TFLOPS} & \multicolumn{3}{c}{Speedup over oneMKL} \\
\cmidrule(lr){4-7} \cmidrule(l){8-10}
Solver & Order & S3 WS (GiB) & oneMKL & Stage~1 & Stage~2 & Stage~3 & Stage~1 & Stage~2 & Stage~3 \\
\midrule
\multirow{4}{*}{LU}
  & 16k &  5.60 & 2.17 &  9.95 &  3.55 &  3.53 & $4.57\times$ & $1.64\times$ & $1.63\times$ \\
  & 32k & 18.00 & 2.04 & 16.53 &  7.01 &  6.40 & $8.10\times$ & $3.44\times$ & $3.13\times$ \\
  & 48k & 17.63 & 2.54 & 21.98 &  9.17 &  7.67 & $8.64\times$ & $3.61\times$ & $2.99\times$ \\
  & 64k & 19.63 & 2.26 & 23.97 & 10.41 &  8.47 & $10.52\times$ & $4.59\times$ & $3.75\times$ \\
\addlinespace[4pt]
\multirow{4}{*}{Cholesky}
  & 16k &  4.50 & 2.11 & 11.61 &  5.56 &  4.39 & $5.50\times$ & $2.63\times$ & $2.08\times$ \\
  & 32k & 15.00 & 2.39 & 21.85 &  9.15 &  6.78 & $9.16\times$ & $3.83\times$ & $2.84\times$ \\
  & 48k & 17.63 & 2.95 & 28.90 &  9.46 &  7.98 & $9.80\times$ & $3.21\times$ & $2.70\times$ \\
  & 64k & 17.63 & 2.77 & 31.55 & 10.74 &  8.57 & $11.36\times$ & $3.87\times$ & $3.09\times$ \\
\bottomrule
\end{tabular}
\end{table}

\paragraph{Timing.}
Solvers are timed call by call, each stage on its own, and we report medians of warm calls. The time covers everything the solver does, including its own residual checks, but not the separate check of the result by the benchmark. For LU, and for Cholesky at 48k and 64k, the methods alternate over three rounds, and speedups are medians of the ratios within each round.
Table~\ref{tab:solvers} uses well-conditioned random matrices. For LU, we take a $U(-1,1)$ matrix and add $N$ to one entry in each row and column, at random positions. For Cholesky, the matrix is symmetric, with $N + 1$ on the diagonal and $U(-1,1)$ entries elsewhere. Stage~1 converges on them in only two refinement steps, so the table shows its speed under favorable conditions. Ill-conditioned matrices slow Stage~1 down or keep it from converging, as we show below for Cholesky and in Section~\ref{sec:limits} for LU.
Between rounds, our times vary by at most 2.1\%, except for 8.9\% in Stage-2 LU at order 16k, while those of oneMKL vary by at most 5.3\%. Accordingly, the speedup of Stage-1 LU at order 64k ranges over $10.2$--$10.7\times$.

\paragraph{Full precision.}
Dense linear solvers are slower than square products: at order 64k, Stage~3 sustains 8.47~TFLOPS on LU and 8.57 on Cholesky, about two thirds of DGEMM at order 16k.
Trailing updates take most of the time (80\% and 75\%), and their shallow $K$ leaves the costs of encoding and CRT spread over less work (Section~\ref{sec:extensions}). Triangular solves and panel factorizations account for most of the rest.
Even so, Stage~3 reaches $3.75\times$ and $3.09\times$ oneMKL without an external BLAS, and Stage~2 reaches $4.59\times$ and $3.87\times$ (Table~\ref{tab:solvers}).
The LU speedups are higher at 64k than at 48k partly because oneMKL slows from 2.54 to 2.26~TFLOPS.
Every run in Table~\ref{tab:solvers} meets the target $R_{\mathrm{HPL}} \le 0.01$ with zero fallback.

\paragraph{Low-precision factorization and refinement.}
Stage~1 performs most of the factorization in BF16 on AMX, and FP64 iterative refinement~\cite{carson2018,haidar2018} then corrects the solution until it meets the same target.
When refinement converges, this is the fastest of the three stages: at order 64k, it reaches 23.97~TFLOPS on LU ($10.52\times$ oneMKL) and 31.55~TFLOPS on Cholesky ($11.36\times$, Table~\ref{tab:solvers}). LU is slower partly because of row swaps, which take 19\% of its time and which Cholesky does not need.
Convergence depends on the condition number $\kappa$ of the matrix: as $\kappa$ grows, the system becomes more ill-conditioned, the low-precision factorization less reliable, and more refinement steps are needed.
On order-16k positive-definite systems with $\kappa$ from $10^2$ to $10^{12}$, the solver never escalates beyond Stage~2 and runs $1.37$--$1.93\times$ as fast as oneMKL \texttt{dposv} and $1.63$--$3.69\times$ as fast as its mixed-precision \texttt{dsposv}.
LU behaves differently: on our ill-conditioned test matrices, from $\kappa = 10^6$ on, trying Stage~1 first makes it slower than oneMKL (Section~\ref{sec:limits}).

\paragraph{Memory and multiple right-hand sides.}
Stage~3 leaves the input matrix $A$ unchanged, because the residual check still needs it, and factors a copy instead.
This copy holds the factors, takes 32~GiB at order 64k, and does not count as workspace.
The workspace serves only the matrix products: without a cap, it takes 19.63~GiB for 64k LU and 17.63~GiB for 64k Cholesky, and it stays this small because the library automatically splits products above order 16k into outer blocks (Section~\ref{sec:extensions}).
The Minimum preset keeps the workspace of 16k LU (2.35~GiB), 16k Cholesky (1.75~GiB), and 32k Cholesky (2.63~GiB) under 3~GiB.
When $A$ may be overwritten, the in-place routines, which follow LAPACK conventions, avoid the copy: peak resident memory at order 64k falls by 31.9~GiB, while LU takes 20\% and Cholesky 4\% longer.
At order 16k, solving 64 right-hand sides together (multi-RHS) with blocked triangular solves makes the solve after the factorization $18$--$22\times$ and Stage-1 refinement $6.4$--$6.7\times$ faster per right-hand side than solving for one alone. Even so, refining 64 solutions takes about ten times as long as refining one, or 63--84\% of the whole Stage-1 solve. With 64 right-hand sides, Stage~1, factorization included, therefore runs $1.31$--$1.83\times$ as fast as oneMKL, down from $4.57$--$5.50\times$ with one, and Stage~3 runs $1.41$--$1.66\times$ as fast. Refinement weighs less at higher orders, and with more right-hand sides, starting directly in Stage~2 or~3 may also be faster.

\section{Limitations and Outlook}
\label{sec:limits}

\paragraph{Wide exponent ranges.}
The entries of a row or column share one scaling exponent~\cite{kawakami2026}, which depends mainly on the largest of them.
When entries in the same row differ widely in size, the small ones lose their low bits: the product as a whole stays accurate, but the errors of single entries grow, visibly so above $\phi = 2$ (Figure~\ref{fig:accuracy}a).
There are two remedies when every entry must be accurate.
By default, the exponent-range guard computes the whole product in AVX-512 FP64 as soon as the largest and smallest entries of any row or column are 36 bits apart.
Alternatively, $s$ can be raised to 20 or more, where even the worst entry at $\phi = 4$ has an error below $2^{-52}$, at the cost of speed (Figure~\ref{fig:blas}(b)). The guard must then be relaxed as well, because its threshold does not depend on $s$.
The optional \texttt{accu} scaling tightens the shifts further, but is so far available only in the single-socket kernel.
In very large problems, ordinary inputs can trigger the guard as well: a $U(-1,1)$ matrix with $\gtrsim 10^9$ entries occasionally contains a number below $2^{-36}$.
This did happen in our tests: under the default 36 bits, 32k Cholesky and 64k LU each triggered one fallback. For linear solvers with $N \ge 32\text{k}$, we therefore raise the threshold to 48 bits through an environment variable.

\paragraph{Small shapes and extreme scaling.}
On 64 cores, encoding, CRT, and thread barriers outweigh the gain from AMX below $N \approx 2560$.
For this reason, \texttt{LD\_PRELOAD} by default forwards real products with $MNK < 2048^3$, or with any dimension below 1536, to native BLAS.
This threshold lies slightly below the crossover, so products between orders 2048 and 2560 run somewhat slower than native BLAS, at $0.87\times$ for order 2048.
The solvers rescale each matrix with a single power of two, so systems that mix entries near $2^{\pm 1000}$ with subnormals, or that need componentwise scaling across right-hand sides, remain out of scope.

\paragraph{Ill-conditioned LU.}
Systems whose entries span too wide a range skip Stage~1 (Section~\ref{sec:extensions}). A system with an ordinary range can still be ill-conditioned, however, which is usually hard to tell in advance, so by default the solver still tries Stage~1 first.
That pays off for well-conditioned systems, but costs time on ill-conditioned LU.
On our LU test matrices of order 16k, the Stage~1 factorization takes only about 0.36~s and most of the time goes into refinement, which grows from 9 steps at $\kappa = 10^2$ to 17 at $10^6$ and turns a $1.14\times$ speedup over \texttt{dgesv} into a slowdown (1.66 against 1.20~s).
From $\kappa = 10^8$ to $10^{12}$, about 1.9~s of refinement still do not converge, and only then does the solver move on to Stage~2, for 2.98--2.99~s in total, although Stage~2 itself takes only about 0.7~s.
Users who know that a system is severely ill-conditioned should therefore skip Stage~1 through the solver options.
The library does not yet make this choice itself. In the future, it could estimate the condition number first, or give up early when refinement stops making progress.
Cholesky does not have this problem: from $\kappa = 10^6$ on, the BF16 factorization itself fails, and the solver escalates at once.

\paragraph{Workspace in other settings.}
Users currently choose the memory budget themselves, because the library does not check how much memory is free.
When the library is called directly, each context keeps a workspace of its own; under \texttt{LD\_PRELOAD}, the whole process has only one, so concurrent calls wait for each other.
Under a budget, inputs that need the AVX-512 fallback also return an error (Section~\ref{sec:extensions}).
How best to manage the workspace across different user applications, and what interfaces this calls for, remains to be explored.

\paragraph{Optimizations that did not pay off.}
We tried the following six ideas but did not adopt them, or use them only in special cases.
Except for the last, they were tested during development, so each number compares only with the control run of the same test:
\begin{enumerate}
  \item \emph{FP64 products beside AMX:} On 4 cores, adding 24--96 \texttt{vfmadd231pd} per step, so that the vector units compute part of the FP64 product, cut net speed at $s = 16$ by 4.3--12.8\%. Unlike the register-only test of Figure~\ref{fig:coexec}(a), these FMAs also load their own data from cache, which is probably why AMX slowed down with as few as 24 of them.
  \item \emph{CRT beside AMX:} On 4 cores at order 8192, 26--51~ms of CRT disappeared into the AMX phase, but that phase itself grew by 40--75~ms, a net loss of 1.4--2.3\%.
  \item \emph{CRT in FP64:} Replacing IFMA with four 39-bit FP64 limbs gave bit-identical results but slowed CRT by 12--17\% at $s = 14$ and $16$.
  \item \emph{Software L3 prefetching:} Order-16k DGEMM ran 5.6\% slower. Top-Down profiling~\cite{yasin2014} showed that prefetching evicted live panels of $B$ and raised DRAM reads by 7.9\%.
  \item \emph{One copy of $B$ for both sockets:} This saves memory, but both sockets then read part of $B$ across the link. At $s = 16$ with $8192^2$ outer blocks, throughput fell from 12.18 to 10.31~TFLOPS and DRAM read bandwidth rose from 77 to 125~GB/s, in runs of about 4\,s. The library therefore does this only when a tight memory budget calls for it (Section~\ref{sec:extensions}).
  \item \emph{Lookahead in LU:} Some cores are set aside to factor the next panel early. This lowered the throughput of Stage~1 by 2.5--29\% at orders 16k to 64k and that of Stage~2 by about 6\% at order 24k, because the trailing updates lost more time without these cores than the overlap saved; only Stage~3 gained, by 5--6\%. The library therefore uses lookahead by default only in Stage~3. Lookahead helped Stage~1 only on the test matrices of the ill-conditioned LU runs above, by up to about 5\% of the whole solve.
\end{enumerate}

\paragraph{Outlook for Diamond Rapids.}
How close Diamond Rapids can bring AMX to its ceiling will probably depend first on L2 throughput (Section~\ref{sec:ablation}), for which Intel has not published figures yet.
Power matters as well: under today's 250\,W cap per socket, the clock at full load is 9\% below the base clock.
Diamond Rapids moves to the newer Intel 18A-P process~\cite{intel_dmr_hc2026}. If that improves energy efficiency, saved cycles should turn into speed more easily.

New instructions~\cite{intel_ise_2026} also open up the design space. \texttt{TILEMOVROW} moves a row of a tile register directly into a vector register. For our kernel, it could remove the detour of the sums through L1, which amounts to 64~KiB each way per micro-tile and modulus at $K = 16\text{k}$.
The buffer in L1, however, also decouples the two units: as soon as a micro-tile is stored, AMX can reuse its accumulator registers for the next one, while AVX-512 reduces the stored one over the following 16 steps.
Direct transfers would have to fetch all 64 rows before those registers are reused, and today's kernel already occupies all eight tile registers.
Whether they can reduce data movement without delaying the next micro-tile therefore depends on the throughput of \texttt{TILEMOVROW} and on how well it runs beside the matrix instructions.
In addition, \texttt{TILELOADDRS} suits the rows of $A$ that cores share, and Advanced Performance Extensions (APX) raise the number of general-purpose registers to 32, which helps to schedule more data streams.
How to rearrange blocking and instruction order around these instructions and the new cache hierarchy remains an open question, to be answered on silicon.

\paragraph{Hardware and measurement scope.}
All measurements use one dual-socket Xeon Gold 6548Y+ host and ICX~2025.3. With GCC~11.4.1, the C11 CRT is also bit-exact.
Energy and memory-controller counters were not available to us, so we report clocks under the 250\,W cap and DRAM reads seen from the cores, not joules or DRAM writes.

\section{Related Work}
\label{sec:related}

\paragraph{Ozaki schemes on GPUs.}
The original Ozaki scheme~\cite{ozaki2012}, now called Ozaki-I, splits the inputs into slices whose products are free of rounding errors, at a cost that grows quadratically with the number of slices.
It came to GPU Tensor Cores first with FP16~\cite{mukunoki2020} and then with INT8~\cite{ootomo2024,uchino2025ozimmu}. Later work analyzed the errors of the integer variant~\cite{abdelfattah2025} and added automatic accuracy control with fallback to native FP64~\cite{schwarz2026}.
Ozaki-II~\cite{ozaki2025ozaki2} replaces the slices with residues, so that the cost grows only linearly, and its GPU library \texttt{GEMMul8}~\cite{uchino2025gemmul8} runs $1.4\times$ as fast as native DGEMM on GH200 and $18.5\times$ on RTX~5080.
Subsequent work extended Ozaki-II to FP8~\cite{uchino2026fp8}, to complex GEMM with three~\cite{uchino2026complex} or two real products~\cite{caday2026twom}, and to Intel Xe2 GPUs~\cite{rostovskis2026xe2}, where INT8 runs about 250 times as fast as native FP64 and the emulation gains $12$--$28\times$.
Other studies cover its error~\cite{uchino2026error}, accuracy guarantees~\cite{brower2026fixed}, a scale-invariant \texttt{fast} scaling~\cite{kawakami2026}, the moduli and formats that need the fewest low-precision products~\cite{mazumder2026}, and the cost of turning inputs into residues~\cite{bayraktar2026}.
On Xeon, by contrast, the theoretical ceiling over native AVX-512 FP64 is only $4\times$ at $s = 16$, so in-core scheduling and shrinking intermediate cache state determine how much of that headroom converts into net speedup.

\paragraph{AMX software on x86 CPUs.}
For deep learning, the batch-reduce GEMM kernel~\cite{georganas2020brgemm} was developed on AVX2 and AVX-512, Tensor Processing Primitives~\cite{georganas2021tpp} also cover AMX tiles, and \texttt{oneDNN}~\cite{onednn} spreads the stores and post-operations of one AMX block evenly over the tile products of the next.
Endo et al.~\cite{endo2026} tune the blocking and tile-register use of a BF16 GEMM.
Intel's manual says that the core usually closes Port~5 while AMX runs, but not whether other instructions can still use it~\cite{intel_opt_manual}.
We measure, class by class, which vector instructions can run beside AMX, and we identify two kinds of work that slow the whole down there: FP64 products and CRT.

\paragraph{CPU FP64 emulation.}
Closest on CPUs are Kouya~\cite{kouya2026mpoz2} and Cui and Liu~\cite{cui2026bf16}.
Kouya applies Ozaki-II to multiple-precision products of 53 to 2048 bits on AMX-INT8 and Arm SVE2-i8mm, with results within 1~ulp.
Cui and Liu emulate FP64 by summing 6 to 21 AMX-BF16 products, a number that trades speed against accuracy.
Our library targets FP64 and is optimized for speed: it overlaps the modular reduction with AMX, keeps its residues in L2, and on two sockets reaches $3.21\times$ oneMKL in real DGEMM and $5.05\times$ in complex ZGEMM with full FP64 accuracy (Figure~\ref{fig:blas}(a)).

\paragraph{Mixed-precision linear solvers.}
Our solver factors in low precision and refines in FP64, following three-precision GMRES iterative refinement~\cite{carson2018} and Tensor-Core linear solvers~\cite{haidar2018}.
In the opposite direction, Kouya uses Ozaki-II to speed up LU beyond FP64 precision~\cite{kouya2026lu}.
Carson and Ma~\cite{carson2026adaptive} choose the Ozaki-II parameters from the accuracy that each trailing update of a block LU needs, and prove the result backward stable; our solver instead fixes $s$ within a stage and lets the residual decide whether to escalate.
Our linear solver unifies native AMX-BF16, reduced-modulus Ozaki-II at default $s = 10$ (configurable 6--14), and full-precision $s = 16$ Ozaki-II behind one FP64 backward-error target on dual-socket Xeon.

\section{Conclusion}
\label{sec:conclusion}

We have presented \texttt{Intel-AMX-Ozaki-FP64}, a highly optimized implementation of the Ozaki-II scheme~\cite{ozaki2025ozaki2} for Xeon processors with AMX.
It is the scheme that makes FP64 arithmetic on AMX possible.
Our work lies in making it fast: we implement every stage from encoding to CRT reconstruction, fuse the Barrett reduction into the AMX loop, and place the data so that the INT8 residues of $C$ stay in L2.
These optimizations support each other.
A cheap reduction can be repeated often, which keeps $C$ small, and a small $C$ leaves room in L2 for taller core blocks, so the matrix unit waits less for data.
On two sockets (64 cores), real and complex products at order 16k thus run at $3.21\times$ and $5.05\times$ oneMKL, and the LU and Cholesky solvers at order 64k reach $3.09$--$3.75\times$ in full precision.

Two lessons may carry over to other processors that place a matrix engine beside their vector units.
First, arithmetic and caches should be designed together, because L2 alone cannot keep AMX busy: at full speed our kernel takes in 64 bytes of operands per cycle, while L2 sustains only about 50.
Second, on a power-limited server, saved cycles do not turn fully into speed: our kernel needs 21.5\% fewer cycles per step than the INT32 design, worth 27\% at a fixed clock, but gains only 20\% in the end, because the clock drops as well.
Inputs with wide exponent ranges still need more moduli or the FP64 fallback, and small products still favor native FP64.
Narrowing these gaps, and testing the new tile instructions of Diamond Rapids on silicon, is left for future work.

\paragraph{Availability.}
\texttt{Intel-AMX-Ozaki-FP64} is released under the MIT license as a standalone C11 and assembly library with \texttt{LD\_PRELOAD} interposition for unmodified binaries, Python bindings, benchmark drivers, and \texttt{results/} logs at \url{https://github.com/Heavy-YYMonster/Intel-AMX-Ozaki-FP64}.

\paragraph{Acknowledgments.}
The author designed the study, ran all measurements on the target Xeon server, verified all code, data, and text, and takes full responsibility for the results.
AI assistance: Gemini~4~Neon aided assembly and C kernel implementation, benchmarking, figure generation, and drafting; GPT-6.3~Astra cross-checked code, microarchitectural claims, and results; and Claude~Opus~5.6 assisted with manuscript revision.
The author thanks the Tsuji group at the Department of Physics, The University of Tokyo, for providing the computing devices, and gratefully acknowledges the support of the Google Antigravity Research Access Program.

\begingroup
\small
\setlength{\bibsep}{2pt plus 0.5pt}
\interlinepenalty=10000
\bibliographystyle{unsrtnat}
\bibliography{refs}
\endgroup

\appendix
\setcounter{table}{0}
\renewcommand{\thetable}{A\arabic{table}}
\renewcommand{\theHtable}{A\arabic{table}}
\section{Instruction Latencies and Issue Intervals}
\label{sec:isa}

\begin{table}[!htbp]
\centering
\small
\setlength{\tabcolsep}{2.8pt}
\caption{Latency and issue interval, in cycles, of the main AMX and 512-bit AVX-512 instructions.
For tile products, 16 / 52 counts from the accumulator register (uops.info) and from the loaded $A$ and $B$ registers, so successive products can accumulate every 16 cycles; for \texttt{vpmulhuw/vpaddd}, 5 / 1 lists the two instructions.
The AVX-512 rows hold while AMX is idle. Beside AMX, our tests show only one pipe left for multiplications, so their issue interval doubles.
Tile loads and stores hit L1d (Section~\ref{sec:cache} gives L2 timings), \texttt{TDPBF16PS} serves the Stage-1 solvers, and $\mu$op means micro-operation.
Values follow Intel's documents for Sapphire Rapids~\cite{intel_opt_manual,intel_tpt_lat} and agree with uops.info measurements on Emerald Rapids~\cite{abel2019uops} to within one cycle; the exception is \texttt{TILELOADDT1}, for which Intel lists 33 cycles and uops.info measures 8.3. In our own test, which streams through 32~KiB, \texttt{TILELOADD} takes 8.3 cycles and \texttt{TILELOADDT1} 17.9.}
\label{tab:isa_ops}
\begin{tabular}{@{}lllrr@{}}
\toprule
Instruction & Unit & Operation and Role & Latency\,(cyc) & Issue\,(cyc) \\
\midrule
\texttt{TDPBSSD}          & AMX TMUL        & $16{\times}64 \times 64{\times}16$ INT8 $\to 16{\times}16$ INT32 (2,048/cyc) & 16 / 52 & 16.0 \\
\texttt{TDPBF16PS}        & AMX TMUL        & $16{\times}32 \times 32{\times}16$ BF16 $\to 16{\times}16$ FP32 (1,024/cyc) & 16 / 52 & 16.0 \\
\texttt{TILELOADD/T1}     & AMX load        & Load 1~KiB \texttt{TMM} tile from L1d (123~B/cyc) & -- & 8.3 \\
\texttt{TILESTORED}       & AMX store       & Store 1~KiB \texttt{TMM} tile to L1d (64~B/cyc) & -- & 16.0 \\
\addlinespace[2pt]
\texttt{vfmadd231pd}      & AVX-512 FMA     & 8-wide FP64 fused multiply-add (2 pipes/core) & 4 & 0.5 \\
\texttt{vpmadd52luq/huq}  & AVX-512 IFMA    & 52-bit unsigned multiply-add, low / high (CRT) & 4 & 0.5 \\
\texttt{vpmulhuw/vpaddd}  & AVX-512 integer & 16-bit high multiply / 32-bit add (reduction) & 5 / 1 & 0.5 \\
\texttt{vpmulld}          & AVX-512 integer & 32-bit low multiply, 2~$\mu$ops (both reductions) & 10 & 1.0 \\
\texttt{vpermd}           & AVX-512 permute & Vector permute across 32-bit elements (1~$\mu$op) & 3 & 1.0 \\
\texttt{vpermt2b}         & AVX-512 permute & Pack two vectors into INT8 residues (3~$\mu$ops) & 4 & 2.0 \\
\bottomrule
\end{tabular}
\end{table}

\end{document}